\pdfoutput=1
\documentclass[english]{article}
\usepackage{xcolor}
\usepackage{graphicx}
\usepackage{geometry}
\usepackage[T1]{fontenc}
\usepackage[utf8]{inputenc}
\usepackage{amsbsy}
\usepackage{caption}
\usepackage{subcaption}
\usepackage{setspace}
\usepackage{multirow}
\usepackage{hyperref}
\usepackage[authoryear]{natbib}
\usepackage{amsmath}
\usepackage{amssymb}
\usepackage{booktabs}
\usepackage{bbm}
\usepackage{algorithm}
\usepackage{algpseudocode}
\usepackage{adjustbox}
\usepackage[normalem]{ulem}
\usepackage{authblk}

\newcommand{\RNum}[1]{\uppercase\expandafter{\romannumeral #1\relax}}
\newcommand{\curlybrackets}[1]{\left\{#1\right\}}
\newcommand{\squarebrackets}[1]{\left[#1 \right]}

\newcommand{\keywords}[1]{%
  \textbf{Keywords:} #1
}

\newlength{\panelwidth}
\AtBeginDocument{\setlength{\panelwidth}{\textwidth}}

\begin{document}
\title{Flexible Bayesian hazard rate modelling with functional form checking using diffusion processes}

\author[1]{Jimmy Huy Tran}
\author[2]{Axel Gandy}
\author[1]{Tore Selland Kleppe}
\author[1]{Jan Terje Kvaløy}
\affil[1]{Department of Mathematics and Physics, University of Stavanger, 4036 Stavanger, Norway}
\affil[2]{Department of Mathematics, Imperial College London, 180 Queen's Gate, SW7 2AZ, London, UK}
\maketitle

\begin{abstract}
In many time-to-event data applications, the functional form of the hazard function is of interest.   For parametric survival models, biased estimates could occur if the hazard function itself is misspecified.
In this paper, a flexible Bayesian survival model is proposed using a diffusion prior. More specifically, a piecewise constant hazard, one of the traditional parametric assumptions of the hazard, is considered in combination with a discretised diffusion prior. Given a prior belief of the family of hazard functions and the underlying distribution of the time-to-event, the log-hazard between two consecutive time knots is assumed to be the sum of the log-hazard prior belief evaluated at a time between the knots and the discretised diffusion. Thus, the diffusion is employed as a noise process to adjust the corresponding hazard function from the prior belief if this is informed by the data, leading to a flexible Bayesian survival model with a summary parameter that can be used as an indicator of deviation from prior hazard belief.
\end{abstract}

\section{Introduction}
In many areas of applications, time-to-event data arise naturally, and due to censoring, special approaches are required. The Cox proportional hazards model is still regarded as a cornerstone approach to analyse time-to-event data \citep{cox1972regression}, and numerous extensions of this model have been developed.

The Cox proportional hazards model entails a semi-parametric structure where the baseline hazard function often is left unspecified, or the cumulative baseline hazard is being estimated non-parametrically at the observed time to events. However, in many time-to-event data applications, the functional form of the baseline hazard function is of interest. For instance, estimating individual survival curves, absolute risk, survival prediction or joint-model estimation, requires a stable estimate of the baseline hazard. In addition, the shape of the baseline hazard function itself might be of interest, indicating how the absolute risk changes over time.  Another recent example is in the context of relative survival and excess hazard monitoring \citep{tran2026cusum}, where a baseline excess hazard function that can be evaluated at any given time point $t$ is required to compute the monitoring chart.

A natural solution is to adopt a parametric proportional hazard model so that the functional form of the baseline hazard model follows e.g. a Weibull hazard or any other parametric function. However, this imposes a strict assumption on the data-generating process. If the parametric form is misspecified, various issues could occur. For instance, if one is interested in the regression coefficients related to covariates, the degree of bias of the regression coefficients could become severe. To alleviate this issue, flexible parametric baseline hazard functions in the form of splines have been considered from a frequentist point of view, see e.g. \citet{royston2002flexible} and \citet{lambert2009further}.

If the situation can be well captured by a simple parametric baseline hazard, this is often preferred. There exists limited literature regarding the question of quantifying the degree of deviation from a particular parametric form of the hazard using a summary quantity. \citet{pena1998smoothcox} proposed formal tests for such hypotheses based on the score process, but the tests require a complete specification of the baseline hazard under the null hypothesis. \citet{pena1998smoothcomposite} allowed for  composite null hypotheses, i.e. if the baseline hazard belongs to a particular parametric family, but covariates were not considered. Therefore, standard approaches for such model checking questions usually rely on different types of diagnostic plots or residuals. For example, one could fit a Cox model and compare graphically the estimated Breslow estimator of the cumulative baseline hazard against a fitted parametric proportional hazard model \citep{collett}. In the case of the Weibull model, the classic approach of plotting $\log(-\log(\hat{S}(t)))$ against $\log(t)$ is also standard. From a residual perspective, the Cox-Snell residuals \citep{coxsnell} are regarded as the standard approach for such model checking. One could also fit several different parametric models including a flexible parametric model using spline and compare using quantities like AIC \citep{akaike1974new}, but this requires fitting several different model specifications.

In this project, a proportional hazard model is assumed, and a flexible Bayesian survival model is proposed using a discretised diffusion prior. In continuous time, the following proportional hazard model of the individual hazard function is considered:
\begin{equation} \label{eq:continuous_proposed_prior}
    h_i(t) =  \exp(\alpha_0(t) + X_i^T \beta) =  \exp(\alpha_0^*(t) + \epsilon(t) + X_i^T \beta)
\end{equation}
Here, $\log h_0^*(t) = \alpha_0^*(t)$ denotes the prior belief of the baseline log-hazard function and $\epsilon(t)$ is a particular chosen diffusion process to correct for the possible deviation from observed data. To enable discretisation, the final baseline log-hazard function $\alpha_0(t)$ follows a piecewise constant function as described in Section \ref{sec:def_piecewise_constant_hazard_model}.

In survival modelling, diffusion processes like the Ornstein-Uhlenbeck and overdamped Langevin diffusion have been used extensively.
\citet{aalen2004survival} considered modelling the hazard rate as a quadratic function of an Ornstein-Uhlenbeck process. \citet{roberts2010latent} worked with the absolute value of the diffusion as the hazard function in the sense that the drift term corresponds to the ordinary differential equation that one would obtain by simply differentiating the hazard function of prior belief with respect to time. This is often referred to as the stochastic perturbation approach \citep{roberts2010latent}. In \citet{hardcastle2025diffusion}, the main interest is to perform survival extrapolation, and the Langevin diffusion is chosen as a prior under a piecewise constant baseline hazard model to incorporate information about the long-term hazard. The idea of using a piecewise constant baseline hazard, often also referred to as piecewise exponential model \citep{friedman1982piecewise}, is very traditional and has been one of the standard parametric choices in the relative survival setting \citep{dickman2004regression, dickman2015Stata}. Given enough observations to cover all intervals, the hazard form becomes more flexible as the number of knots defining the intervals increases. In that case, \citet{hardcastle2025diffusion} also assume the possibility of letting the number and locations of knots change, leading to a dimension-changing posterior. Thus, complicated Monte Carlo sampling techniques like the Forward Event Chain Monte Carlo \citep{michel2020forward}, an irreversible Monte Carlo sampler based on a piecewise deterministic Markov process, are used together with sticky dynamics \citep{bierkens2023sticky} as an alternative to the reversible jump MCMC method \citep{green1995reversible}. Other priors for the coefficients of the piecewise constant model have also been proposed like Gamma process prior and random-walk prior, see e.g. \citet{ibrahim2001bayesian} and \citet{lazaro2021bayesian}.

The proposed method is motivated by a similar question considered in the stochastic perturbation approach \citep{roberts2010latent}. However, the use of the diffusion process is fundamentally different. In summary, the piecewise constant baseline hazard similar to the approach of \citet{hardcastle2025diffusion} is considered. Whereas the stochastic perturbation approach incorporates the prior belief of the baseline hazard function directly into the drift term of the stochastic differential equation (SDE) inducing the diffusion process for the hazard/log-hazard, the proposed method adopts a discretisation of \eqref{eq:continuous_proposed_prior}. This reduces the issues of explosive solutions of SDEs that can arise when the drift term depends on the prior belief. In addition, it simultaneously estimates the parameters of the prior belief hazard $\alpha_0^*$ together with the actual flexible hazard model itself.
It is argued that a particular parameter that determines the noise diffusion process can be used as an indicator measure of deviation between the assumed prior belief and the true underlying baseline hazard. A sign of deviation between the true and assumed baseline hazard is observed if the posterior is shifted towards larger values than the chosen prior. Thus, compared to the other alternatives, the proposed method jointly estimates the prior belief and the flexible model at the same time and provides a quantity measuring deviation between the two.

To avoid the complexity of a dimension-changing posterior that emerges when treating the number of knots as a parameter as in \citet{hardcastle2025diffusion}, a fixed number of knots with relatively small spacing is considered here. The latter is made possible in the Bayesian framework due to the adopted prior. Then, the model can be fitted using standard Hamiltonian Monte Carlo (HMC) methods such as the No U-Turn algorithm by \citet{hoffman2014no}, which is implemented in Stan \citep{JSSv076i01}, making it easier for users to modify the model specification.

The structure is as follows: Section \ref{sec:background} provides the notation and background before introducing the proposed method. Section \ref{sec:section_3} illustrates the benefits of the method by simulation experiments and compares with diffusion-based alternatives. Section \ref{sec:real_data} applies the method to available data sets before Section \ref{sec:summary} concludes with a summary. Source code for the implementations and numerical experiments is available at \url{https://github.com/jihut/flexible_hazard_diffusion}.

\section{Background and setup} \label{sec:background}
Consider a situation with $n$ observations of right-censored survival data $(T_1^*,\delta_1,X_1),\ldots,(T_n^*,\delta_n,X_n)$.  Here, $T_i^*$ is the observed time, $\delta_i$ an event indicator
and $X_i \in \mathbb R^p$ is the covariate vector. It is assumed that the censoring procedure is non-informative, i.e. the censoring time does not relate to any knowledge about the time to event. Let $h_i(t)$ denote the hazard function from \eqref{eq:continuous_proposed_prior} and $S_i(t)=P(T_i >t)$ the survivor function for individual $i$.
The function $h_0(t) := \exp(\alpha_0(t))$ is referred to as the baseline hazard function and can be interpreted as the common shape of the hazard over time for all observations before the function is scaled depending on the covariate effects via multiplication by $\exp(X_i^T\beta)$ with $\beta = (\beta_1, \dots, \beta_p) \in \mathbb R ^p$. Depending on the specification of $h_0(t)$, different parametric survival models can be obtained. For example, setting $h_0(t) = ab t^{a-1}$ implies that, conditional on the covariates, the observations have Weibull distributed survival times with the common shape parameter $a$ and individual scale parameter $b \exp(X_i^T\beta)$. However, if the observations are not Weibull distributed, the hazard function is misspecified and the resulting estimated Weibull model could lead to untrustworthy estimates of the covariate effects and individual survivor functions.

In the following, a flexible model based on the discretisation of \eqref{eq:continuous_proposed_prior} is proposed. In Sections \ref{sec:def_piecewise_constant_hazard_model} and \ref{sec:diffusion_def}, elements needed to employ \eqref{eq:continuous_proposed_prior} are discussed before the details of the proposed approach are presented in Section \ref{sec:flexible_hazard_ou}.

\subsection{Piecewise constant hazard model} \label{sec:def_piecewise_constant_hazard_model}

An option for specifying a parametric baseline hazard model without explicitly assuming an underlying distribution is a piecewise constant hazard function of the form
\begin{equation} \label{eq:piecewise_constant_haz_model}
    h_0(t)=\exp{\squarebrackets{\sum_{k=1}^K \Bar{\alpha}_k \mathbbm  1(t \in (t'_{k-1}, t'_k])}},
\end{equation}
where $t'_k$, $k = 0, \dots, K$, are the knots that define the $K$ intervals in which the hazard is constant within each interval, $t'_0 = 0$ and $\Bar{\alpha}_k$, $k = 1, \dots, K$, represent the value of the log-hazard in the $k$-th time band. To work directly in an unconstrained space, it is standard to consider the log-hazard function instead:
\begin{equation} \label{eq:piecewise_constant_log_haz_model}
  \log h_0(t)=  \alpha_0(t)={\sum_{k=1}^K \Bar{\alpha}_k \mathbbm  1(t \in (t'_{k-1}, t'_k])}
\end{equation}
From a frequentist perspective, the number of knots and the corresponding positions must be chosen in a proper manner so that there are enough events throughout the bands for the maximum likelihood estimation (MLE) procedure to converge. A natural specification is to have smaller bands in the beginning, where often most of the events happen, and longer bands in the later part to avoid convergence issues when fewer events or observed times are available.
However, a desire to capture the shape of the hazard more smoothly would be an argument for shorter bands. In the Bayesian approach, the latter is achievable by defining a reasonable prior. Therefore, choosing the piecewise constant baseline hazard as the underlying $h_0(t)$ with a sensible prior can lead to a very flexible hazard model.

\subsection{Diffusion process} \label{sec:diffusion_def}
The motivation is to use diffusions as the noise process for the model defined by \eqref{eq:continuous_proposed_prior} with the baseline being \eqref{eq:piecewise_constant_haz_model}. A stochastic process $Y = \curlybrackets{Y_t: t \geq 0}$ is known as a diffusion process if it is a solution of the following stochastic differential equation (SDE) \citep{oksendal2003stochastic}:
\begin{equation} \label{eq:sde_original}
    dY_t = \mu(Y_t, t) dt + \sigma(Y_t, t)dW_t
\end{equation}
Here, $\mu(Y_t, t)$ is known as the drift, $\sigma(Y_t, t)$ is the volatility/diffusion and $W=\curlybrackets{W_t: t \geq 0}$ represents the standard Brownian motion/Wiener process. For instance, when setting $\mu(Y_t, t) = \theta(\mu - Y_t)$ and $\sigma(Y_t,t)=\sigma$ for some mean reversion parameter $\theta > 0$, the mean parameter $\mu \in \mathbb R$ and the volatility parameter $\sigma > 0$, $Y_t$ is the Ornstein-Uhlenbeck (O-U) process with $N(\mu, \sigma^2 / (2\theta))$ as the stationary distribution. If $Y_t$ solves
\begin{equation} \label{eq:sde_langevin}
    dY_t = \frac{1}{2} \nabla \log \pi(Y_t) \sigma^2 dt + \sigma dW_t,
\end{equation}
then $Y_t$ is known as the overdamped Langevin diffusion with a stationary distribution represented by the probability density function $\pi$. In general, SDEs do not have analytic solutions, and numerical discretisation is required to approximate the solution. The Euler-Maruyama discretisation \citep{platen2010numerical} is a standard scheme given that $\mu(Y_t, t)$ is Lipschitz and the volatility is assumed to be constant:
\begin{equation} \label{eq:euler_maruyama}
    Y_{t+\Delta} = Y_t + \mu(Y_t, t)\Delta  + \sigma \sqrt{\Delta} Z_{t+\Delta}
\end{equation}
Here, $\Delta$ denotes the step size of the discretisation while $Z_t \sim N(0,1)$ for all $t > 0$. In the special case of an O-U process, the transition density is exactly known such that Euler-Maruyama discretisation can be avoided. According to the exact transition density, the process can be discretised in the following way:
\begin{equation} \label{eq:ou_process_exact_transition_density}
    Y_{t+\Delta} = Y_t \exp(-\theta \Delta) + \mu (1 - \exp(-\theta \Delta)) + \sqrt{\frac{\sigma^2}{2\theta}(1 - \exp(-2 \theta \Delta))} Z_{t+\Delta}
\end{equation}

\subsection{Flexible hazard model with hazard checking using O-U process} \label{sec:flexible_hazard_ou}
In this section, motivated by a similar question as for the stochastic perturbation method \citep{roberts2010latent}, a new approach of using a diffusion as a prior is proposed. The purpose is to assess the deviation of the underlying hazard functional form from the prior belief during the observation period while being able to correct for this difference to obtain a flexible hazard model. Assume that $h_0^*(t)$ represents the prior belief of the hazard. Only the functional form is specified, while the parameter vector $\psi$ that induces a particular hazard under the given family is not fixed. A concrete example is the Weibull hazard $h_0^*(t) = a b t ^ {a-1}$, where $\psi = (a, b)^T$ and the parameter vector are unknown.
A prior is then chosen for the parameter vector $\psi$. For the proposed model, it is firstly assumed that $h_0(t)$ from \eqref{eq:piecewise_constant_haz_model} follows a similar structure as $h_0^*(t)$.
In the log-hazard scale, assuming that $\Delta$ is relatively small, the important behaviour of the prior belief can be incorporated as the first contribution to the piecewise constant log-hazard $\Bar{\alpha}_k$. For a given band, this could be done by e.g. considering the midpoint of the prior belief hazard given as $\Tilde{\alpha}_k = \alpha_0^*((t_k'+t_{k-1}') / 2)$ or the band-average defined by $\Tilde{\alpha}_k = \log((H_0^*(t_{k})-H_0^*(t_{k-1})) / (t_{k}-t_{k-1}))$, where  $H_0^*(t) = \int_0^t h_0^*(u)du$ represents the cumulative prior belief hazard.
These choices avoid the issue of getting infinity as value. For instance, the latter occurs if the left endpoint of the first time band, i.e. $t_0' = 0$, is used in the setting of a Weibull hazard with shape parameter $a < 1$.

To facilitate that the true hazard could differ from the assumed prior knowledge, a noise term  $\epsilon_k$ is added to $\Tilde{\alpha}_k$, where $\epsilon_k$ comes from a discretised O-U process with mean $\mu = 0$ and some mean reversion and volatility parameter $\theta$ and $\sigma$, respectively. The idea is therefore somewhat similar to the stochastic perturbation approach mentioned in Section \ref{sec:diffusion_in_survival}. However, the construction is different because the prior belief is not explicitly included in e.g. the drift term of the SDE. Thus, one continues to work with the same diffusion regardless of the choice of prior hazard. Combining these two terms together, the final proposed prior for $\Bar{\alpha}_k$ based on the O-U process is therefore
\begin{equation} \label{eq:proposed_prior_nr1}
    \Bar{\alpha}_k = \Tilde{\alpha}_k + \epsilon_k,
\end{equation}
where $\epsilon_k$s are distributed according to a discretised O-U process at a constantly spaced ($\Delta$) time grid and $\Tilde{\alpha}_k$ is either the midpoint or the band-average of the prior belief hazard. This can be seen as a discretised version of equation \eqref{eq:continuous_proposed_prior}. Since the exact transition density is available, the following discretisation scheme for an O-U process will be used for the remainder of the text:
\begin{equation} \label{eq:proposed_prior_nr2}
    \epsilon_k = \epsilon_{k-1} \exp(-\theta \Delta) + \sqrt{\frac{\sigma^2}{2\theta}(1 - \exp(-2 \theta \Delta))} Z_k
\end{equation}

The volatility $\sigma$ and the mean reversion parameter $\theta$ may be seen as characterising the degree of deviation from the prior belief $h_0^*(t)$. If there is clear evidence in the data that the observations are distributed according to a distribution admitting $\alpha_0^*(t)$ as the true log-hazard, one would expect that $\sigma$ should be small while $\theta$ is larger. Equivalently, the corresponding variance $\sigma^2/(2\theta)$ of the stationary normal distribution should not be large to reduce the contribution of the noise term $\epsilon_k$. The idea is to exploit these quantities as a form for model checking, i.e. if the assumption of $\alpha_0^*(t)$ is suitable for the given data set. Consequently, the final estimated hazard will be a flexible function due to the piecewise constant model with small knot spacing, adapting to the data according to the degree of $\theta$ and $\sigma$. For model checking, it is therefore convenient to define priors for $\theta$ and $\sigma$ and examine how they compare with the corresponding marginal posteriors. Given that the prior of $\sigma$ is heavily skewed towards zero, it is expected that the posterior is shifted away from zero to some degree depending on the violation of $\alpha_0^*(t)$. This will be exploited to check whether the underlying baseline hazard is different from the prior belief $\alpha_0^*(t)$. To finalise the model, priors for the regression coefficients are also specified.

Instead of parameterising the diffusion prior and the corresponding model in terms of the mean reversion parameter $\theta$ and volatility parameter $\sigma$, it is also useful to express the diffusion by the stationary variance and correlation of $\alpha_{0_t}$ and $\alpha_{0_{t+1}}$, which allows for simpler interpretation.
For instance, when working with observed times in years, this corresponds to the correlation of the noise in the log-hazard in a time period of a year. Recall that $\gamma = \sigma^2/(2\theta)$ is the variance of the stationary normal distribution for the O-U process of interest. Similarly, the stationary correlation of $\alpha_{0_t}$ and $\alpha_{0_{t+\tau}}$ is given by $\rho = \exp(-\theta  \tau )$ for some $\tau > 0$. Therefore, in the current context, $\tau = 1$ and $\rho = \exp(-\theta)$. Consequently, instead of defining priors for $\theta$ and $\sigma$, the parameters of interest in the actual sampling procedure are $\gamma$ and $\rho$. Simple manipulations lead to $\theta = -\log \rho$ and $\sigma = \sqrt{-2\gamma \log\rho} = \sqrt{2 \gamma \theta}$ so that the corresponding noise process coming from a discretised O-U process with the exact transition density becomes
\begin{equation} \label{eq:true_transition_density_proposed_prior_nr3}
    \epsilon_k = \epsilon_{k-1} \rho^\Delta + \sqrt{\gamma (1 - \rho^{2\Delta})} Z_k.
\end{equation}
As before, one would expect the stationary variance $\gamma$ of the diffusion to be larger if the true underlying hazard differs from the predefined family of hazard given by $h_0^*(t)$.

\subsubsection{Baseline hazard checking strategy} \label{sec:hazard_checking_strategy}

Based on the above discussion, the degree of hazard deviation can be informed via $\gamma$. From these observations, a direct quantitative comparison is to compute the difference between the posterior and prior mean and/or median of $\gamma$. Whenever the posterior mean is larger than the prior mean, especially by a substantial amount with respect to the size defined by the prior, the evidence of the true underlying baseline hazard deviating from the assumed form $h_0^*(t)$ is stronger.
This strategy is simple, but the choice of e.g. prior mean and variance of $\gamma$ represents a form of trade-off between better detection of smaller hazard deviations and more accurate estimation of the actual hazard function.
An alternative that could potentially balance between these two cases is to introduce a mixture of a wide and narrow component as a prior for $\gamma$. Let $D \sim \text{Bernoulli}(w)$. If $D = 0$, $\gamma$ comes from the narrow component with density $p(\gamma \mid D=0)$. Similarly, if $D=1$, $\gamma$ is distributed according to a distribution with density $p(\gamma \mid D = 1)$ that allows for larger values of $\gamma$. Then, the corresponding final prior density of $\gamma$ is $p(\gamma) = (1-w) p(\gamma \mid D = 0) + w p(\gamma \mid D = 1)$.

Intuitively, if there is a significant deviation between the true underlying hazard and the corresponding prior belief, $\gamma$ should be large and the probability of $\gamma$ coming from the wider component $D=1$ should be closer to 1. With $w=0.5$, an alternative approach to decide if there is a deviation is to compute a mean estimate of $R(\gamma) = p(\gamma \mid D = 1) / (p(\gamma \mid D = 1) + p(\gamma \mid D = 0))$ across the posterior samples of $\gamma$. From Appendix \ref{app:mixture_prior_ou_variance}, it is possible to argue that $\mathbb E_{\gamma \mid \text{data}}(R(\gamma) \mid \text{data}) = P(D = 1 \mid \text{data})$. When setting a threshold of 0.5, one can classify the data set as a scenario of hazard deviation if $P(D = 1 \mid \text{data}) > 0.5$. The difficulties arising from such a prior for sampling with HMC can be mitigated by taking advantage of recent advancements in locally adaptive step size HMC methods \citep{bou2025within, tran2026locally} available in e.g. the Python package \texttt{walnutpie} \citep{ward_walnutpie_2026}, which works directly with models written in Stan.
Further details regarding the given approach can be found in Appendix \ref{app:mixture_prior_ou_variance}. Simulation experiments illustrating how the strategy performs compared to the standard scheme are presented in Appendix \ref{app:add_figures}, showing scenarios where the mixture approach might be beneficial.

\section{Simulated examples, comparisons and extensions} \label{sec:section_3}
\subsection{Simple illustration examples of the model and the strategy} \label{sec:simple_illustrations}
To clarify the behaviour of the posterior in different circumstances, an explicit example is now presented based on a simulated scenario. Consider a situation where 5000 observations are simulated. Administrative censoring is introduced after 10 years of survival by simulating the censoring time from a uniform distribution defined between 0 and 10. For a given observation $i$, the corresponding time to event of interest $T_i$ is simulated using the proportional hazard assumption with the baseline being the Weibull hazard, i.e.
\begin{equation} \label{eq:weibull_individual_haz_eq}
        \Tilde{h}_i(t):=\Tilde{h}_0(t)\exp(X_i^T\beta) = \Tilde{a} \Tilde{b} t^{\Tilde{a}-1} \exp(X_i^T\beta)
\end{equation}
with $\Tilde{a} = 0.65$ and $\Tilde{b} = 0.25$.
The covariates and regression coefficients are the same as in the simulation study of \citet{tran2026cusum}. For completeness, they are listed in Table~\ref{table:covariates_sim} in Appendix~\ref{app:table}.

Consider a situation where $h_0^*(t) = \Tilde{h}_0(t)$. From now on, unless mentioned otherwise, $\Tilde{\alpha}_k$ is specified according to the band-average approach. A reason for this choice is demonstrated later. To fit the proposed model, priors for $\gamma$, $\rho$, $a$, $b$ and $\beta$ must be specified together with the knot spacing $\Delta$. A smaller value of $\Delta$ leads to a more flexible model as it naturally captures more changes. However, this implies a parameter space of larger dimension that will increase the computational effort. For this example, $\Delta = 0.1$ is chosen, although $\Delta = 0.01$ also works well. This is mainly to show that even with a grid that is not in the absolutely finest resolution (essentially assuming a change in the hazard roughly per five weeks if the time unit is in years), the corresponding posterior still leads to a flexible model that captures the main shape of the true hazard.
The prior of $\gamma$ is chosen to be an inverse gamma distribution with shape and scale parameter set to 3 and 0.2, respectively. For $\rho$, a beta prior with shape parameters equal to 3 and 0.5 is used while $\beta_j$, $j = 1, \dots, p$, inherits a standard normal distribution as the prior. Finally, both of the Weibull parameters $a$ and $b$ have an exponential prior with rate parameter set to 1.
The model is fitted using Stan via the R package \texttt{rstan}, where 10 independent chains are simulated. Each chain runs for 20000 iterations, with the former half being discarded as burn-in, producing 100000 samples in total across 10 chains.
It is observed that the chains have converged well.

\begin{figure}[!tb]
    \centering
    \includegraphics[width=\panelwidth]{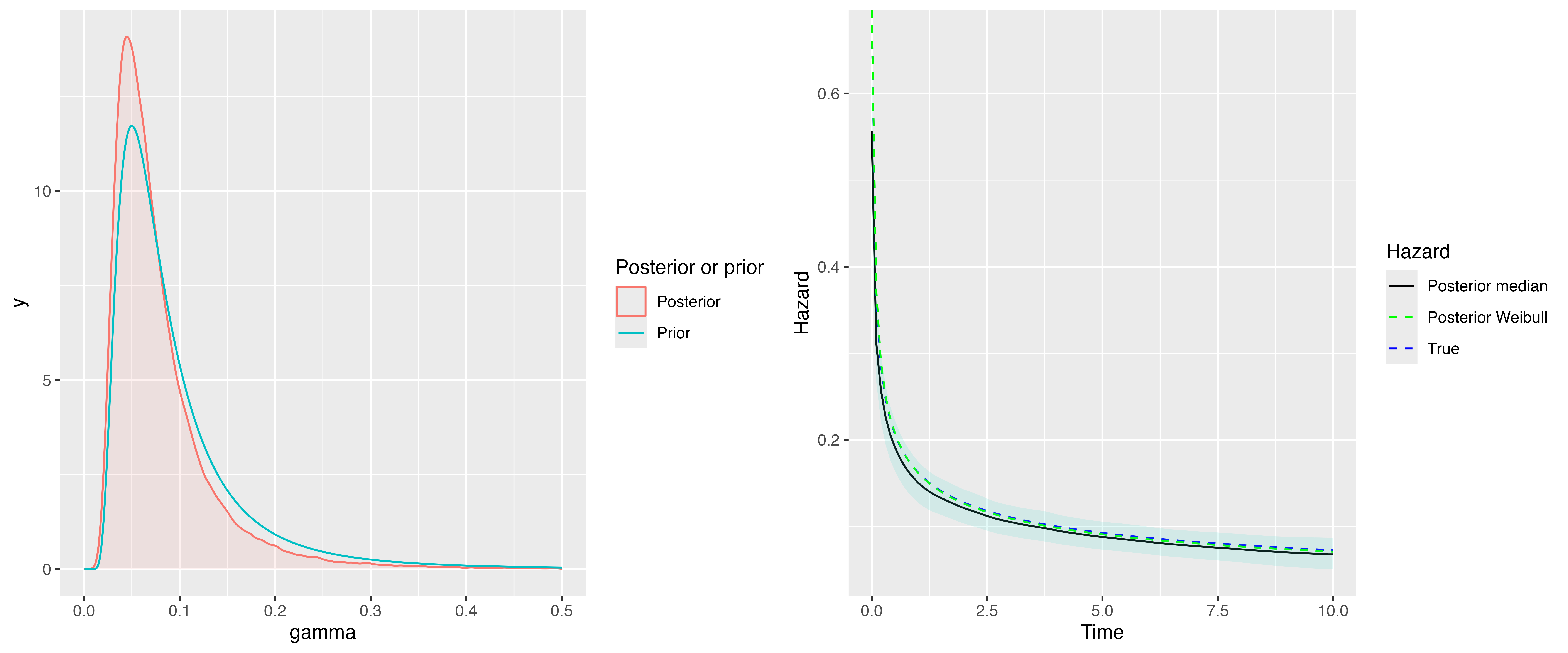}
    \caption{Left plot: A comparison of the kernel density estimates of the 100000 samples from the marginal posterior of $\gamma$ under the given model and the true marginal prior density of $\gamma$. The prior mean of $\gamma$ in this case is 0.1. Right plot: A plot of the posterior median baseline hazard curve (black solid curve), the corresponding 95\% credible interval (light blue shaded area), the true Weibull baseline hazard function (blue dashed line) that the observations are simulated from and the estimated Weibull hazard function obtained from the posterior median of the shape and scale parameters (green dashed line).}
    \label{fig:true_weibull_example_nr1}
\end{figure}

Figure \ref{fig:true_weibull_example_nr1} shows the corresponding posterior results of the model. From the left plot, the samples of the marginal posterior of $\gamma$ lead to a kernel density estimate that has moved slightly towards the left. The prior mean for the inverse gamma distribution with shape $3$ and scale $0.2$ is $\gamma_0 = 0.10$, but the estimated marginal posterior mean of $\gamma$ is roughly 0.08. Therefore, this indicates that the prior of the stationary variance is too large and that the noise term should be even weaker, indicating no evidence that the underlying baseline hazard of the observations is different from the a priori specified $h_0^*(t)$. In general, one expects to obtain a marginal posterior that is approximately identical to the prior or comparable to the one obtained in Figure \ref{fig:true_weibull_example_nr1} if $h_0^*(t) = \Tilde{h}_0(t)$ or if there is too little evidence in the data to indicate a deviation, given the chosen prior.

To illustrate the opposite case where $h_0^*(t)$ is misspecified with respect to the true baseline hazard $\Tilde{h}_0(t)$, consider simulating time to events from the following baseline hazard function:
\begin{align}
    \Tilde{f}_0(t) &= 0.5 \Tilde{a}_1 \Tilde{b}_1 t ^ {\Tilde{a}_1 - 1} \exp(-\Tilde{b}_1 t ^ {\Tilde{a}_1}) + 0.5 \Tilde{a}_2 \Tilde{b}_2 t ^ {\Tilde{a}_2 - 1} \exp(-\Tilde{b}_2 t ^ {\Tilde{a}_2}), \\
    \Tilde{F}_0(t) &= \int_{0}^{t} \Tilde{f}_0(u) \, du = 1 - (0.5 \exp(-\Tilde{b}_1 t ^ {\Tilde{a}_1}) + 0.5 \exp(-\Tilde{b}_2 t ^ {\Tilde{a}_2})), \\
    \Tilde{h}_0(t) &= \Tilde{f}_0(t) / (1 - \Tilde{F}_0(t)). \label{eq:weibull_haz_mixture}
\end{align}
Thus, $\Tilde{h}_0(t)$ is the resulting hazard function of a mixture of two Weibull distributions with equal weight of $0.5$. Although a rather peculiar choice of the hazard, the corresponding functional form constitutes a relevant example to clarify the proposed method. Following the same simulation setup for the covariates and the values of $\beta$, $T_i$ is simulated from the hazard function expressed by $\Tilde{h}_i(t)=\Tilde{h}_0(t) \exp(X_i^T \beta)$ with $\Tilde{h}_0(t)$ following \eqref{eq:weibull_haz_mixture}. Here, $\Tilde{a}_1 = 5, \Tilde{b}_1 = 1, \Tilde{a}_2 = 0.5, \Tilde{b}_2 = 1$. To fit the proposed model, $h_0^*(t)$ is set to the standard Weibull hazard, leading to a situation of hazard misspecification. The previous choices of priors and settings in Stan are also adopted.

\begin{figure}[!tb]
    \centering
    \includegraphics[width=\panelwidth]{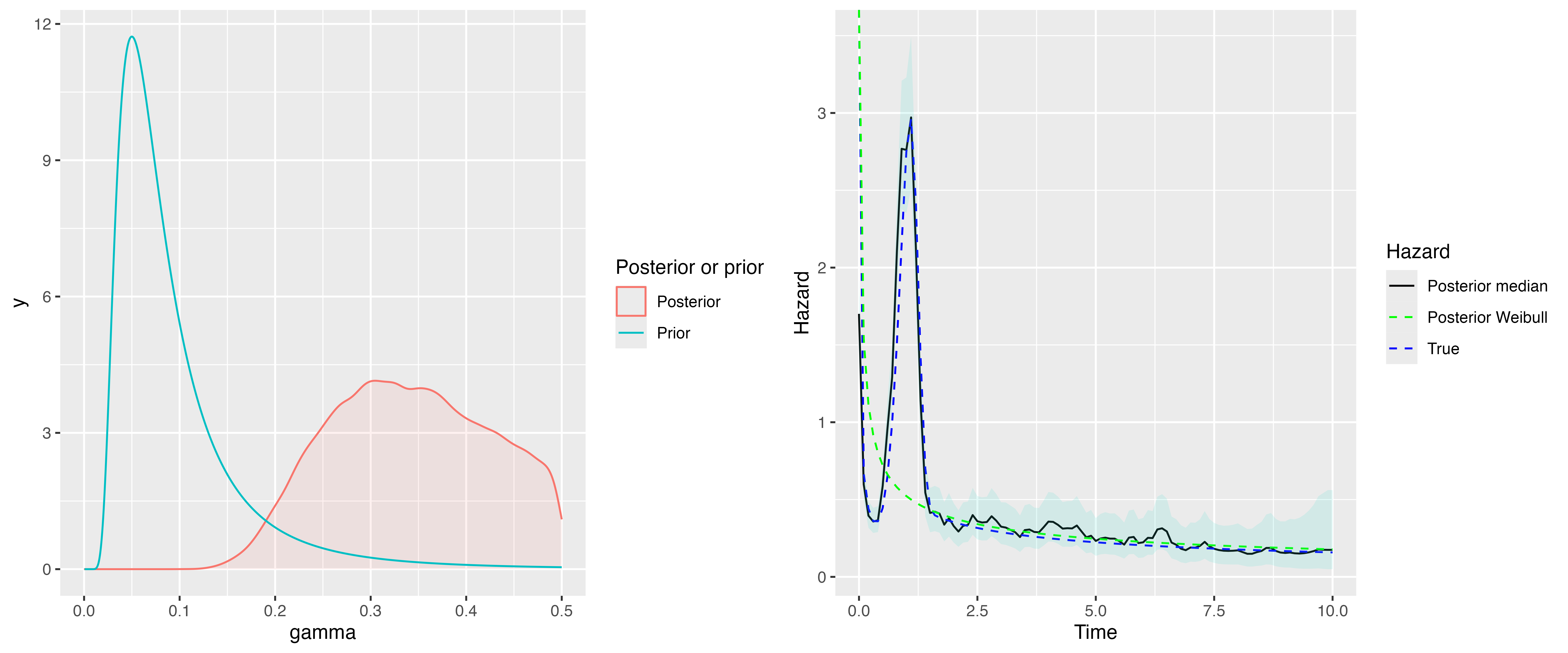}
    \caption{Left plot: A comparison of the kernel density estimates of the 100000 samples from the marginal posterior of $\gamma$ under the given model and the true marginal prior density of $\gamma$. The prior mean of $\gamma$ is 0.1 in this case. Right plot: A plot of the posterior median baseline hazard curve (black solid curve), the corresponding 95\% credible interval (light blue shaded area) and the true hazard function, which is a mixture of two Weibull hazards (blue dashed line), that the observations are simulated from and the estimated Weibull hazard function obtained from the posterior median of the shape and scale parameters (green dashed line). }
    \label{fig:true_weibull_mixture_example_ou_nr1}
\end{figure}

From Figure \ref{fig:true_weibull_mixture_example_ou_nr1}, there is a significant difference between the marginal posterior samples of $\gamma$ and the chosen inverse gamma prior based on the left plot. The estimated posterior is heavily shifted towards larger values of $\gamma$ compared to the normal range of the prior. Whereas the prior mean is $0.1$, the estimated marginal posterior mean is now roughly $0.47$. Because $h_0^*(t)$ implies a misspecification of the baseline hazard, the effect of the noise process must be stronger in order to correct for this fact. Then, the resulting estimates of the baseline hazard $h_0(t)$ will deviate from $h_0^*(t)$ to adapt to the true underlying shape $\Tilde{h}_0(t)$. This can be observed from the right plot of Figure \ref{fig:true_weibull_mixture_example_ou_nr1}, where the final posterior median hazard and the corresponding credible intervals manage to capture the shape of the true hazard form very well, albeit with more volatility due to the stronger stationary variance required to move away from ${h}^*_0(t)$.

As a small note, a prior distribution of $\gamma$ with a smaller mean is considered for both of the scenarios above. This is done by e.g. changing $\gamma \sim \text{InvGamma}(3, 0.2)$ to $\gamma \sim \text{InvGamma}(3, 0.02)$. The posterior results of the hazard are somewhat comparable to Figure \ref{fig:true_weibull_example_nr1} and \ref{fig:true_weibull_mixture_example_ou_nr1}, hence these results have been omitted here.

\subsection{Comparison to other alternatives of survival modelling using diffusions} \label{sec:diffusion_in_survival}
As mentioned in the introduction, both of the processes mentioned in Section \ref{sec:diffusion_def} have been studied in the past for modelling survival data. To further motivate the proposed method, in terms of the piecewise constant hazard model defined by \eqref{eq:piecewise_constant_log_haz_model}, an adaptation of the stochastic perturbation by \citet{roberts2010latent} and the extrapolation framework of \citet{hardcastle2025diffusion} can be employed. The descriptions are deferred to Appendix \ref{app:other_diffusions}, see also e.g. \citet{hardcastle2025diffusion} for further details.

In short, the proposed method and the stochastic perturbation are similar as both try to correct for the deviation from the prior belief hazard. However, the latter incorporates this information directly in the drift term of equation \eqref{eq:sde_original} so that the volatility part will correct for the discrepancy from the prior belief if this is observed in the data. It is argued in Appendix \ref{app:other_diffusions} that this specification of the drift term can lead to numerical instability even for a standard choice of the prior baseline hazard like the Weibull. On the other hand, the stationary distribution approach focuses mainly on using a Langevin diffusion to achieve a desirable behaviour of the hazard outside of the observation period.

Consider again the same simulation setup leading up to Figure \ref{fig:true_weibull_example_nr1}. However, the observations are now subject to administrative censoring after five years of survival. Also, to observe the extrapolation effect, assume one is interested in 15-year survival. For the proposed method, the prior specification is identical to that in the previous examples. To make the stochastic perturbation approach more comparable with the proposed method, the same prior belief is also used with identical priors for the shape and scale parameters of $h_0^*(t)$. In addition, although the volatility parameter $\sigma$ is usually prespecified in \citet{roberts2010latent}, the same inverse gamma prior as in the previous section is chosen for $\sigma$. For the stationary distribution approach, $\sigma \sim \text{InvGamma}(3, 0.2)$ with $\pi = \mathcal{N}(\mu_\pi = -1.5, \sigma^2_\pi = 0.5^2)$. Thus, one expects that, as $t \rightarrow \infty$, $h_0(t)$ will follow a log-normal distribution defined by the given parameters. 10 chains running for 2000 iterations with the former half being discarded are generated with each method using Stan. It is verified that the chains have converged.

\begin{figure}[!tb]
     \centering
     \begin{subfigure}[b]{\panelwidth}
         \centering
         \includegraphics[width=\linewidth]{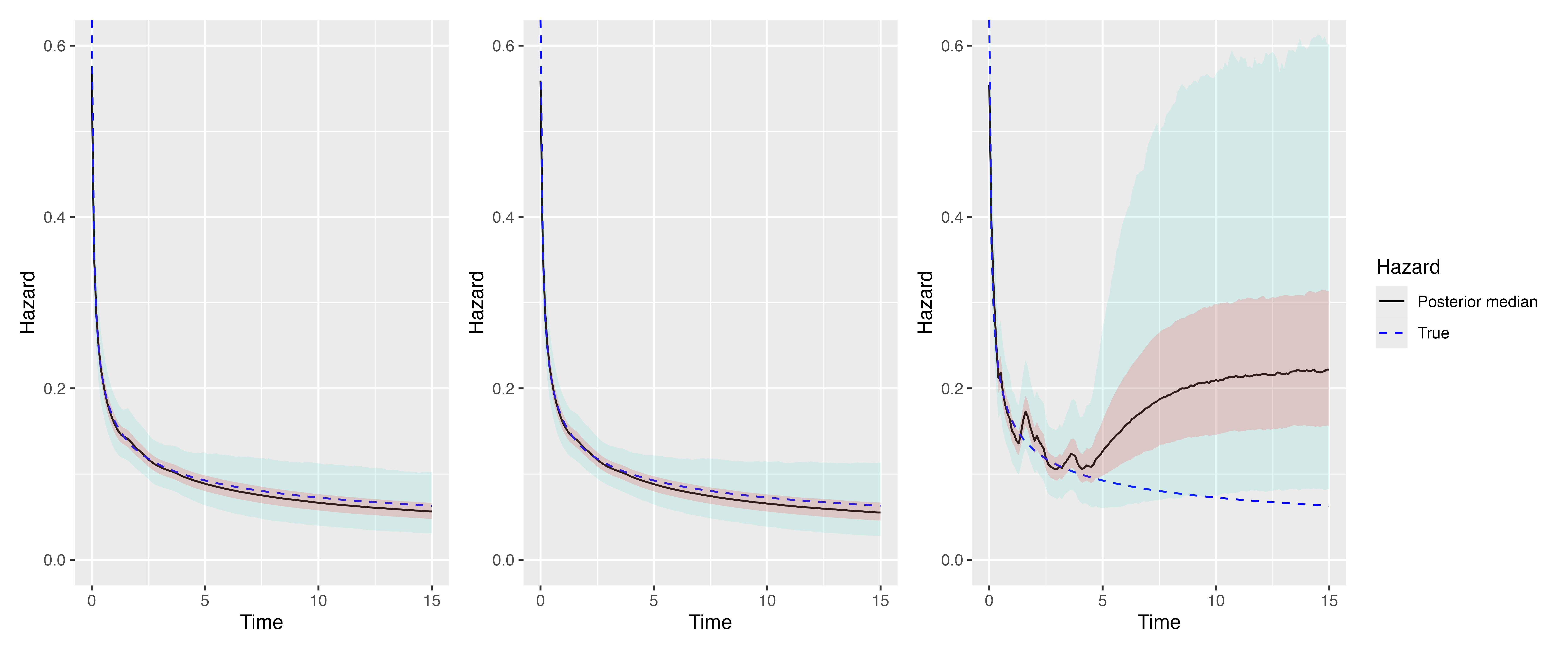}
         \caption{True Weibull scenario}
         \label{fig:comparison_true_weibull_posterior_hazard}
     \end{subfigure}
     \par\vspace{6pt}
     \begin{subfigure}[b]{\panelwidth}
         \centering
         \includegraphics[width=\linewidth]{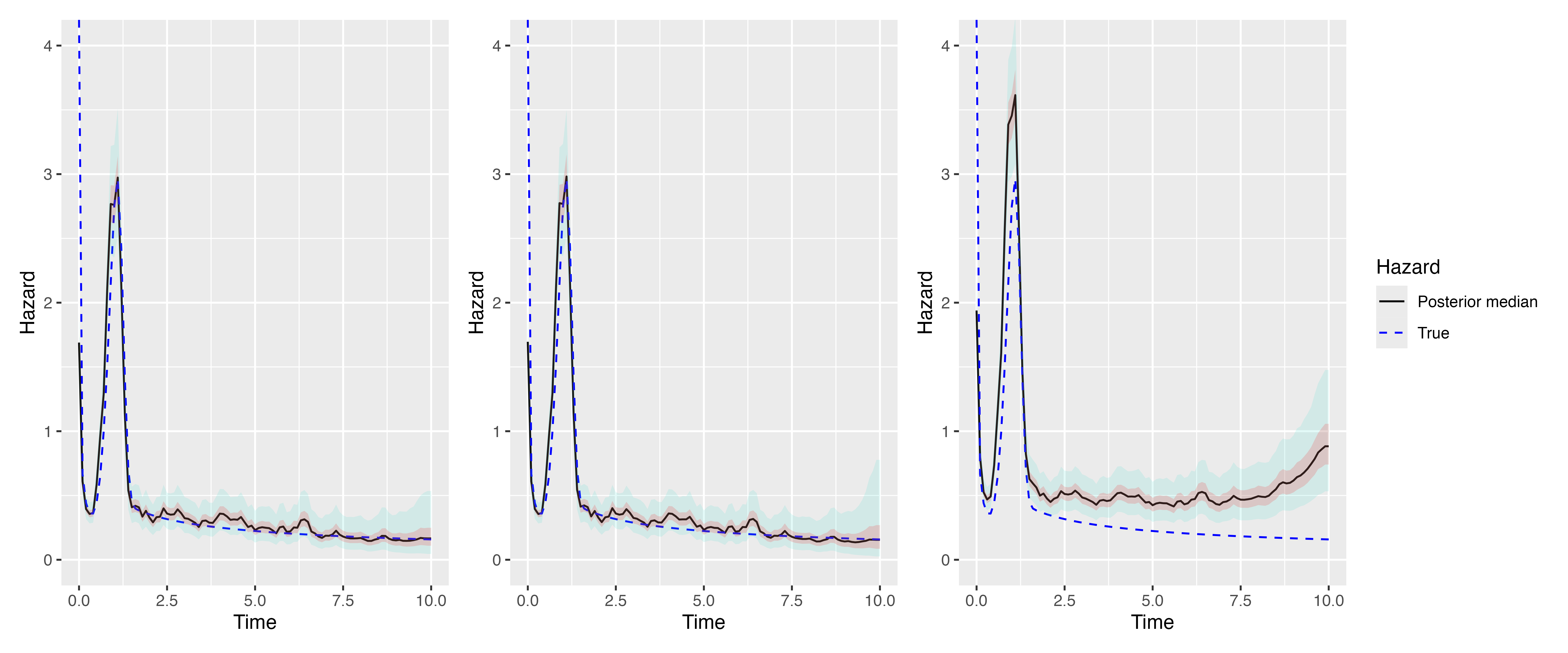}
         \caption{True Weibull mixture scenario.
         }
         \label{fig:comparison_true_weibull_mixture_posterior_hazard}
     \end{subfigure}
     \caption{Comparison of the posterior hazard under the three diffusion prior methods with the piecewise constant model. Left plot: The proposed method. Middle plot: Stochastic perturbation. Right plot: Stationary distribution/Langevin approach. The red shaded area corresponds to the 50\% credible interval while the light blue represents the 95\% credible interval.}
     \label{fig:comparison_posterior_hazard}
\end{figure}

Figure \ref{fig:comparison_true_weibull_posterior_hazard} plots the posterior median hazard curves and the corresponding credible intervals obtained by the three different methods. Not surprisingly, the proposed method and the stochastic perturbation approach have similar behaviours as both are motivated by the same question and the prior hazard functional form is correctly specified in this case. Once the model from the two methods reaches the extrapolation period where no observed times are available, the prior belief $h^*_0(t)$ will control the functional form. Thus, for these two methods, the extrapolation is determined by $h^*_0(t)$ and the corresponding posterior parameters of $h^*_0(t)$ informed during the period with observations.

In contrast, when defining $\pi$ as the given normal density for the stationary distribution method, the hazard increases and the median hazard approaches a given constant as the diffusion starts to dominate when the extrapolation period is reached. This constant is indeed the median of the specified log-normal distribution.
In Appendix \ref{app:other_diffusions}, Figure \ref{fig:comparison_true_weibull_sample_paths} shows 100 randomly chosen posterior hazard paths from each method. One can observe that the variance is much larger in the extrapolation period because this is indeed encoded by the chosen parameters of the stationary log-normal distribution. Thus, this example shows that the former two and the stationary distribution are somewhat conceptually different in the extrapolation period and originally intended for two distinct purposes.

Next, consider a situation where the Weibull mixture hazard given by \eqref{eq:weibull_haz_mixture} is the true underlying hazard. Administrative censoring is performed after 10 years of survival. Under the prior belief of a Weibull hazard, one should expect a more substantial difference across all three methods due to the hazard misspecification, especially in the extrapolation period. For the proposed method and the stochastic perturbation approach, the same priors as in the previous example are used. Regarding the stationary distribution alternative, $\pi = \mathcal{N}(\mu_\pi = 0, \sigma^2_\pi = 0.25^2)$ so that the median hazard should be equal to 1 in the stationary regime.

From Figure \ref{fig:comparison_true_weibull_mixture_posterior_hazard}, the difference between the proposed method and the stochastic perturbation approach in the extrapolation period is now substantial. Although one can expect that the two give a comparable extrapolation according to $h_0^*(t)$ and the corresponding posterior samples of the shape and scale parameter, the credible bands behave quite drastically differently. As discussed in Appendix \ref{app:other_diffusions}, the drift term in the log-hazard scale when choosing the Weibull hazard as the prior belief corresponds to $(a-1)/t$. Thus, the extrapolation does not take into consideration the obtained posterior of the scale parameter at all. In addition, the given drift term yields an SDE that has an explosive solution, which can be related to the rapid increase of the upper credible band.

Although the posterior median hazard and the corresponding credible intervals of the proposed method are comparable to the stochastic perturbation approach in the time period with observations, it behaves quite differently in the extrapolation period. Using the simple idea of interpreting the perturbation as an additive noise process via the diffusion, one does not need to include the prior belief directly into the SDE formulation. When choosing the noise process to be an O-U process, exact transition can also be used. Thus, many of the numerical problems that arise with discretising the SDE are avoided while still achieving a similar goal. Additionally, the process is more stable so that the corresponding stationary variance parameter of the O-U process $\gamma$ can be used for model checking in terms of the functional form of the baseline hazard function. This is illustrated by the individual sample paths presented in Appendix \ref{app:other_diffusions}.

In contrast, the stationary distribution technique tries to pull the marginal distribution of the log-hazard at a given time $t$ when $t\rightarrow \infty$ towards the specified $\pi$. Because the stationary distribution in the hazard scale corresponds to a log-normal with mean parameter equal to 0, the median in the hazard scale is $\exp(0) = 1$. Thus, the posterior median hazard curve starts to flatten out and will converge to this value when $t\rightarrow \infty$. Note how the force from the diffusion is rather strong in this case. Even between 2.5 and 7.5 years of follow-up where data observations are available, the posterior hazard is slightly larger than the true hazard.

\subsection{A note on extending from an O-U process to a kinetic Langevin diffusion} \label{sec:flexible_hazard_kinetic_langevin}
Currently, an O-U process is used as an additive noise process to correct for the deviation from $\alpha_0^*(t)$ if this is indeed the case.
Examining Figure \ref{fig:true_weibull_mixture_example_ou_nr1},
one can observe that the posterior hazard curves are rather volatile. To force a smoother result, a natural alternative is to set a prior for $\gamma$ that has more weight towards values closer to 0. However, this might also lead to previously mentioned problems such as the spikes not being captured as well as in the Weibull hazard mixture example. In addition, if the prior variance of $\gamma$ is very modest together with a very small prior mean, the tightness of the prior might potentially lead to $\gamma$ not being able to move to higher values when required. Then,  the final posterior hazard curves will follow almost exactly $h_0^*$ with very small randomness, even if the true underlying hazard deviates by a certain degree from $h_0^*$. To alleviate this issue, a potential solution is to replace the standard O-U process with a special case of the kinetic (underdamped) Langevin diffusion. A variant of this approach is discussed in Appendix \ref{app:kinetic_langevin_approach}, illustrating situations where the kinetic Langevin might be more preferable.

\subsection{Further simulations} \label{sec:further_sims}
In this subsection, further simulation experiments are performed. For all scenarios, 5000 synthetic observations are generated with censoring times simulated from the uniform distribution. The covariate distribution and regression coefficients are also identical to Section \ref{sec:simple_illustrations}. The same applies for the set of the priors chosen for the parameters in the model. More specifically, it is investigated how the model performs when the degree of deviation between a standard Weibull baseline hazard and $\Tilde{h}_0$ used to simulate the observations varies. In Appendix \ref{app:piecewise_constant_sim}, a scenario where $h_0^*$ is chosen to be a piecewise constant function is also examined. It is illustrated that the resulting model manages to indicate a deviation via the posterior $\gamma$ if $\Tilde{h}_0(t)$ is indeed continuous, and a similar result can be observed for the opposite situation.

Consider a situation where the times to event are simulated from the following baseline hazard function:
\begin{equation} \label{eq:varying_degree_deviation_weibull}
    \Tilde{h}_0(t) = \Tilde{a} \Tilde{b} t^{\Tilde{a}-1} \exp(kt)
\end{equation}
This corresponds to a standard Weibull baseline hazard function multiplied by the factor $\exp(kt)$. Hence, if $k=0$, the standard Weibull baseline is recovered. Otherwise, $\Tilde{h}_0(t)$ will be different from the Weibull, where a larger absolute value of $k$ implies a larger deviation from the Weibull distribution. It is of interest to examine how large $k$ must be in absolute value until the Ornstein-Uhlenbeck approach detects the deviation, given the current number of simulated observations. For that purpose, six different values of $k$ are examined: $-0.50, -0.25, -0.10, 0.10, 0.25, 0.50$.

\begin{figure}[!tb]
     \centering
     \begin{subfigure}[b]{\panelwidth}
         \centering
         \includegraphics[width=\textwidth]{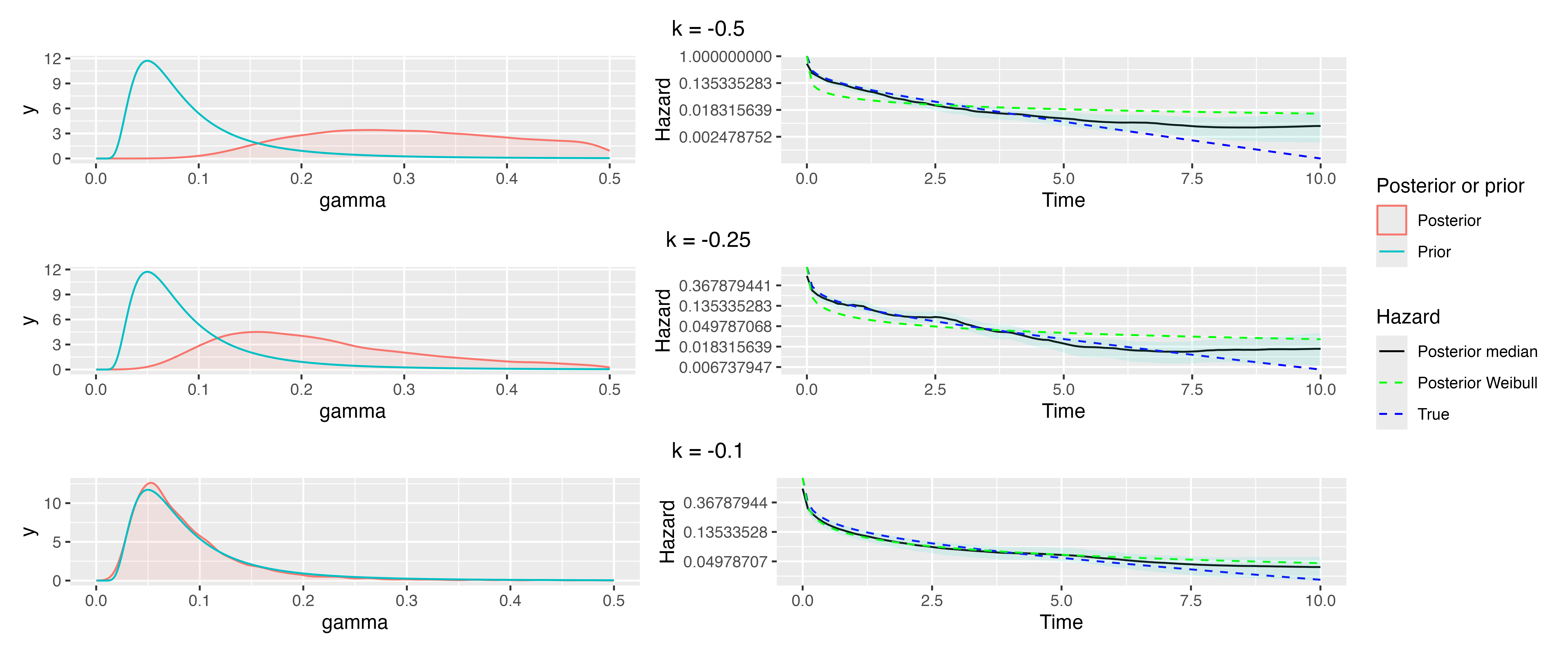}
         \caption{Negative values of $k$}
         \label{fig:small_sample_size_varying_degree_non_weibull_10_year_negative_k_OU}
     \end{subfigure}
     \par\vspace{6pt}
     \begin{subfigure}[b]{\panelwidth}
         \centering
         \includegraphics[width=\textwidth]{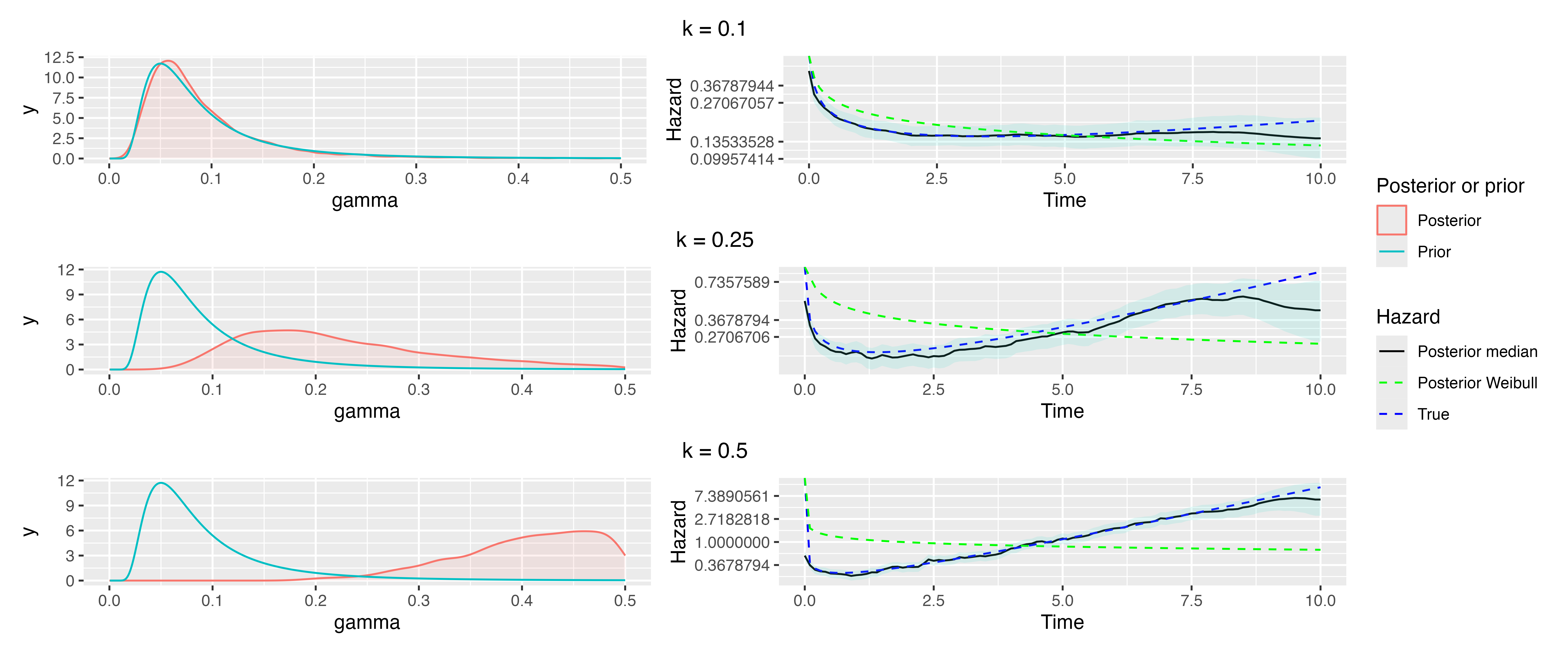}
         \caption{Positive values of $k$}
         \label{fig:small_sample_size_varying_degree_non_weibull_10_year_positive_k_OU}
     \end{subfigure}
     \caption{Results of the Ornstein-Uhlenbeck approach when the true underlying hazard is given by \eqref{eq:varying_degree_deviation_weibull} for a range of values of $k$. The 10-year survival scenario is considered here. The number of simulated observations is set to 5000. Left plot: A comparison of the kernel density estimates of the 10000 samples from the marginal posterior of $\gamma$ under the given model and the true marginal prior density of $\gamma$. The prior mean of $\gamma$ is 0.1 in this case. Right plot: A plot of the posterior median baseline hazard curve (black solid curve), the corresponding 95\% credible interval (light blue shaded area), the true hazard function defined by \eqref{eq:varying_degree_deviation_weibull} (blue dashed line) that the observations are simulated from and the estimated Weibull hazard function obtained from the posterior median of the shape and scale parameters (green dashed line). Here, the y-axis is plotted in log-scale. }
     \label{fig:small_sample_size_varying_degree_non_weibull_10_year_OU}
\end{figure}

First, the 10-year survival scenario is considered. For each value of $k$, 10 independent chains are generated with 1000 iterations performed for both the warmup and sampling period, leading to 10000 samples across the 10 chains. Examining the scenarios of $k < 0$, Figure \ref{fig:small_sample_size_varying_degree_non_weibull_10_year_negative_k_OU} shows that the underlying true hazard deviates significantly from the standard Weibull hazard for $k = -0.50$. The posterior samples of $\gamma$ constitute a kernel density estimate that is shifted much further towards larger values than what one has assumed via the prior distribution of $\gamma$. From the right plot of Figure \ref{fig:small_sample_size_varying_degree_non_weibull_10_year_negative_k_OU}, one can observe that certain parts of the estimated Weibull hazard using the obtained posterior median of the shape and scale parameter are located outside of the credible bands defined by the actual final posterior hazard using the piecewise constant model.

Reducing the absolute value of $k$ towards 0, the posterior samples of $\gamma$ start to contract towards the prior when $k = -0.25$ and $k = -0.10$. When $k = -0.25$, one can still observe similar traits as in the case of $k = -0.50$. On the other hand, when $k = -0.10$, the difference between the true underlying hazard and a standard Weibull baseline hazard is not large enough, with the credible bands of the final posterior hazard covering the estimated Weibull hazard obtained from the posterior median of the shape and scale parameter. Thus, the posterior samples of $\gamma$ induce a kernel density estimate that has an even lighter upper tail than the prior. This can also be seen by comparing the posterior and prior mean of the $\gamma$ parameter.

In contrast to $k = -0.10$, Figure \ref{fig:small_sample_size_varying_degree_non_weibull_10_year_positive_k_OU} shows that the kernel density estimate of the posterior $\gamma$ seems to be slightly shifted towards larger values if $k = 0.1$, although not by a significant amount. Nevertheless, the estimated posterior Weibull is slightly outside of the credible bands defined by the final posterior hazard, thus leading to this observation. If $k = 0.25$ and $k = 0.50$, it is evident that $\gamma$ must be larger than what has been defined through the prior in order to capture the deviation from the assumed Weibull hazard.

A small observation from Figure \ref{fig:small_sample_size_varying_degree_non_weibull_10_year_OU} is that after around five years of survival, the final posterior median hazard curve does not match as well to the true underlying hazard for the majority of the choices of $k$. This is likely due to the nature of \eqref{eq:varying_degree_deviation_weibull} under the current setup such that there is not enough information during the last five years and the assumed hazard form starts to take over. Therefore, a similar exercise is performed with administrative censoring introduced after five years of follow-up. The results are presented in Figure \ref{fig:small_sample_size_varying_degree_non_weibull_5_year_OU} in Appendix \ref{app:add_figures}. Now, the corresponding posterior median and true hazard curve seem to be more comparable. The remaining observations and traits discussed before are essentially the same in this scenario as well, except for the case of $k = 0.10$, where the posterior and prior $\gamma$ are even much more similar now, indicating that it is hard to detect any deviation for this particular value of $k$ given the current simulated sample size and follow-up period.

Finally, simulation results related to the detection rate following the proposed strategy are presented. Here, the rule is to classify as deviation between the prior belief and the true underlying baseline hazard if the posterior mean of $\gamma$ is larger than the prior mean. Table \ref{tab:posterior_mean_gamma} presents the results of the posterior means of $\gamma$ across 1000 simulated data sets for different scenarios already considered. For the first example of Section \ref{sec:simple_illustrations}, the band-average approach gives a smaller false alarm rate than the midpoint, given that the priors of the parameters and sample size are identical. In addition, although it is already seen that the difference to a Weibull is quite minimal when considering \eqref{eq:varying_degree_deviation_weibull} with $k=-0.1$, the band-average approach on average gives a larger posterior mean of $\gamma$ compared to the prior mean for increasing sample size. In other words, the detection rate according to the strategy also increases with sample size when band-average is used. If an inverse gamma prior for $\gamma$ with prior mean 0.1 is chosen under the midpoint method, the posterior mean becomes smaller when the sample size increases, which leads to even less detection of deviation. Based on these results, the band-average method seems to be the preferable approach. In Appendix \ref{app:add_figures}, a similar exercise regarding the detection rate is also performed using the approach with a mixture prior of $\gamma$.

\begin{table}[!htb]
\centering
\setlength{\tabcolsep}{4pt}
\renewcommand{\arraystretch}{0.9}
\resizebox{\columnwidth}{!}{%
\begin{tabular}{lcccccccc}
\toprule
 & & & \multicolumn{6}{c}{Mean of posterior means (proportion of posterior means $>$ prior mean)} \\
\cmidrule(lr){4-9}
 & & & \multicolumn{2}{c}{$n = 1\,000$} & \multicolumn{2}{c}{$n = 5\,000$} & \multicolumn{2}{c}{$n = 10\,000$} \\
\cmidrule(lr){4-5} \cmidrule(lr){6-7} \cmidrule(lr){8-9}
Scenario & $\Delta$ & Prior mean & Midpoint & Band average & Midpoint & Band average & Midpoint & Band average \\
\midrule
True Weibull & 0.1 & 0.1 & 0.0928 (0.114) & 0.0907 (0.075) & 0.0856 (0.019) & 0.0833 (0.003) & 0.0849 (0.014) & 0.0819 (0.000) \\
 & 0.1 & 0.01 & 0.0101 (0.352) & 0.0100 (0.293) & 0.0101 (0.333) & 0.0094 (0.121) & 0.0105 (0.457) & 0.0091 (0.074) \\
\addlinespace[2pt]
Non-Weibull ($k = -0.1$) & 0.1 & 0.1 & 0.0969 (0.233) & 0.1016 (0.375) & 0.0931 (0.185) & 0.1057 (0.597) & 0.0923 (0.129) & 0.1072 (0.681) \\
 & 0.1 & 0.01 & 0.0104 (0.494) & 0.0110 (0.655) & 0.0133 (0.814) & 0.0210 (0.977) & -- & -- \\
 & 0.01 & 0.1 & 0.1000 (0.339) & 0.1034 (0.420) & 0.1023 (0.484) & 0.1109 (0.743) & -- & -- \\
\addlinespace[2pt]
Non-Weibull ($k = 0.1$) & 0.1 & 0.1 & 0.1116 (0.576) & 0.1049 (0.450) & 0.1231 (0.924) & 0.1091 (0.716) & 0.1300 (0.991) & 0.1120 (0.864) \\
\addlinespace[2pt]
Weibull mixture & 0.1 & 0.1 & 0.6893 (1.000) & 0.6782 (1.000) & 0.4925 (1.000) & 0.4832 (1.000) & -- & -- \\
\bottomrule
\end{tabular}%
}
\caption{Results of the posterior means of $\gamma$ across 1000 simulated data sets for a range of simulation scenarios. For each data set, 10 independent chains with 1000 iterations for both the warmup and sampling period are simulated. Except for $\gamma$, the priors of the remaining parameters are the same as in the previous examples. The true Weibull scenario corresponds to a situation where the true underlying hazard matches with the prior belief. Depending on the scenario, different combinations of sample size $n$ in each data set, prior mean of $\gamma$ (0.1 corresponds to setting the shape parameter to 3 and scale to 0.2 as before for the inverse gamma prior, 0.01 sets the scale to 0.02) and knot spacing are used. }
\label{tab:posterior_mean_gamma}
\end{table}

\section{Real data examples} \label{sec:real_data}

In this section, the proposed methodology is applied to available real data sets. For all cases, 10 independent chains are generated with 1000 iterations for both the warmup and sampling period. It is verified that the chains have converged and the MCMC samples obtained from Stan are reliable. The priors for the model parameters are the same as in Section \ref{sec:simple_illustrations}.

\subsection{FLCHAIN data set}
In this subsection, the model is applied to the FLCHAIN data set available from the \texttt{survival} R package. The main motivation behind the data set is to study the relationships between serum free light chain and the hazard. Given the original data set, the \texttt{chapter} variable is omitted first before removing the rows with missing values. This leads to a situation of 6524 individuals. Then, the relevant predictors included in the model are \texttt{age}, \texttt{sex}, \texttt{kappa}, \texttt{lambda}, \texttt{creatinine}, \texttt{flc.grp} and \texttt{sample.yr} \citep{therneau2015package}. For simplicity, the latter two are interpreted as categorical variables. 10-year survival is considered so that all observed times larger than 10 years are censored.

\begin{figure}[!htb]
    \centering
    \includegraphics[width=\panelwidth]{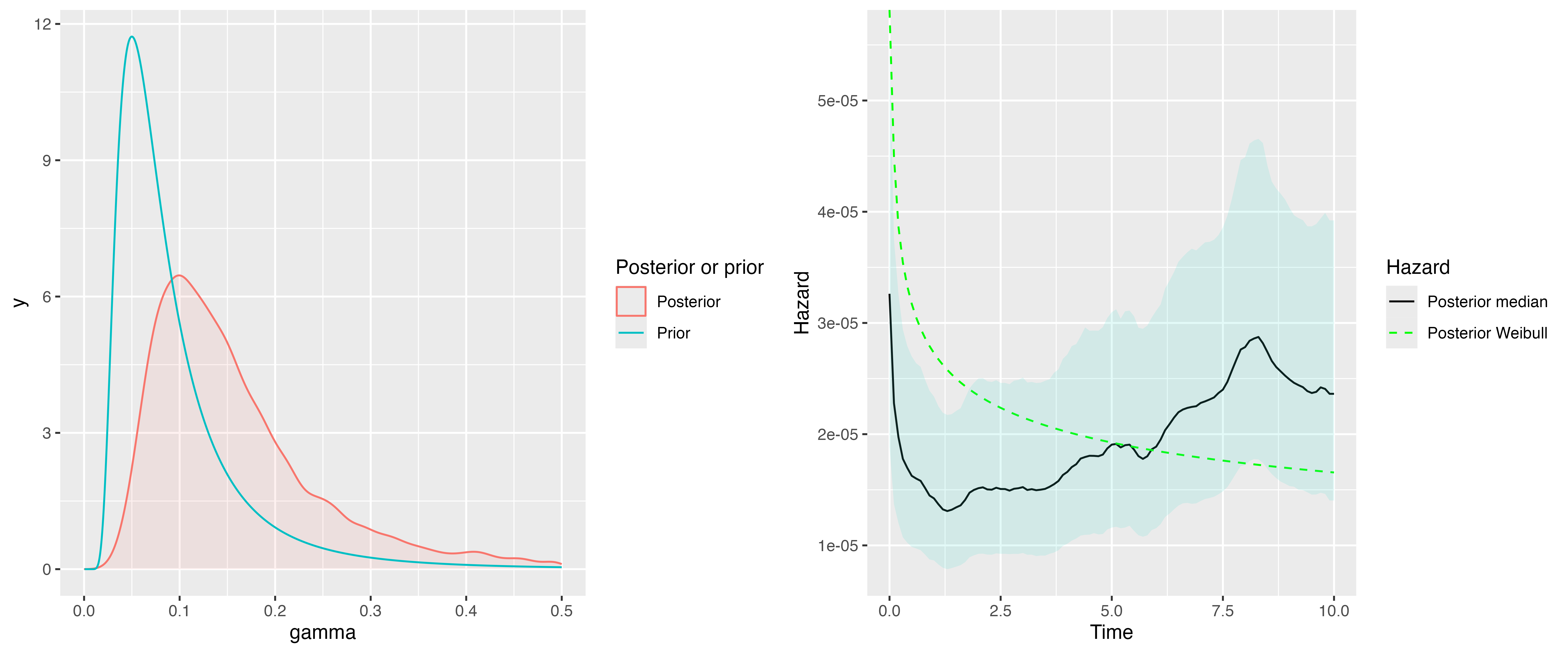}
    \caption{Posterior results of the model based on the Ornstein-Uhlenbeck approach fitted to the FLCHAIN data set. Left plot: A comparison of the kernel density estimates of the 10000 samples from the marginal posterior of $\gamma$ under the given model and the true marginal prior density of $\gamma$. The prior mean of $\gamma$ in this case is 0.1. Right plot: A plot of the posterior median baseline hazard curve (black solid curve), the corresponding 95\% credible interval (light blue shaded area) and the estimated Weibull hazard function obtained from the posterior median of the shape and scale parameters (green dashed line).}
    \label{fig:flchain_ou}
\end{figure}

Figure \ref{fig:flchain_ou} shows that the kernel density estimate based on the posterior samples of $\gamma$ is much more shifted towards higher values than the prior.
This indicates that the simple Weibull baseline might not be adequate for this data set considering the choice of 0.1 as prior mean of $\gamma$.
Looking at the obtained final posterior median hazard curve itself, the form is non-monotonic even in the time period with tighter credible bands.

\subsection{German Breast Cancer Study Group (GBSG)}
Now, the proposed model is illustrated using the well-known German Breast Cancer data set, which is also publicly available in the \texttt{survival} R package. The data set contains 686 patients with a range of different potential prognostic variables such as age, menopausal status, tumour size etc. For illustration purposes, only patients from grade 2 and grade 3 are considered here. In addition, the model is fitted to each grade category separately. Thus, there are 444 observations  diagnosed with grade 2 and 161 individuals that are classified with grade 3. One is interested in modelling the 5-year survival. Hence, all patients with observation time larger than 5 years are censored. Seven predictors are included when fitting the model: \texttt{age}, \texttt{meno}, \texttt{size}, \texttt{nodes}, \texttt{pgr}, \texttt{er} and \texttt{hormon}. To increase the numerical stability, \texttt{age}, \texttt{pgr} and \texttt{er} are all centred and standardised.

\begin{figure}[!tb]
     \centering
     \begin{subfigure}[b]{\panelwidth}
         \centering
         \includegraphics[width=\textwidth]{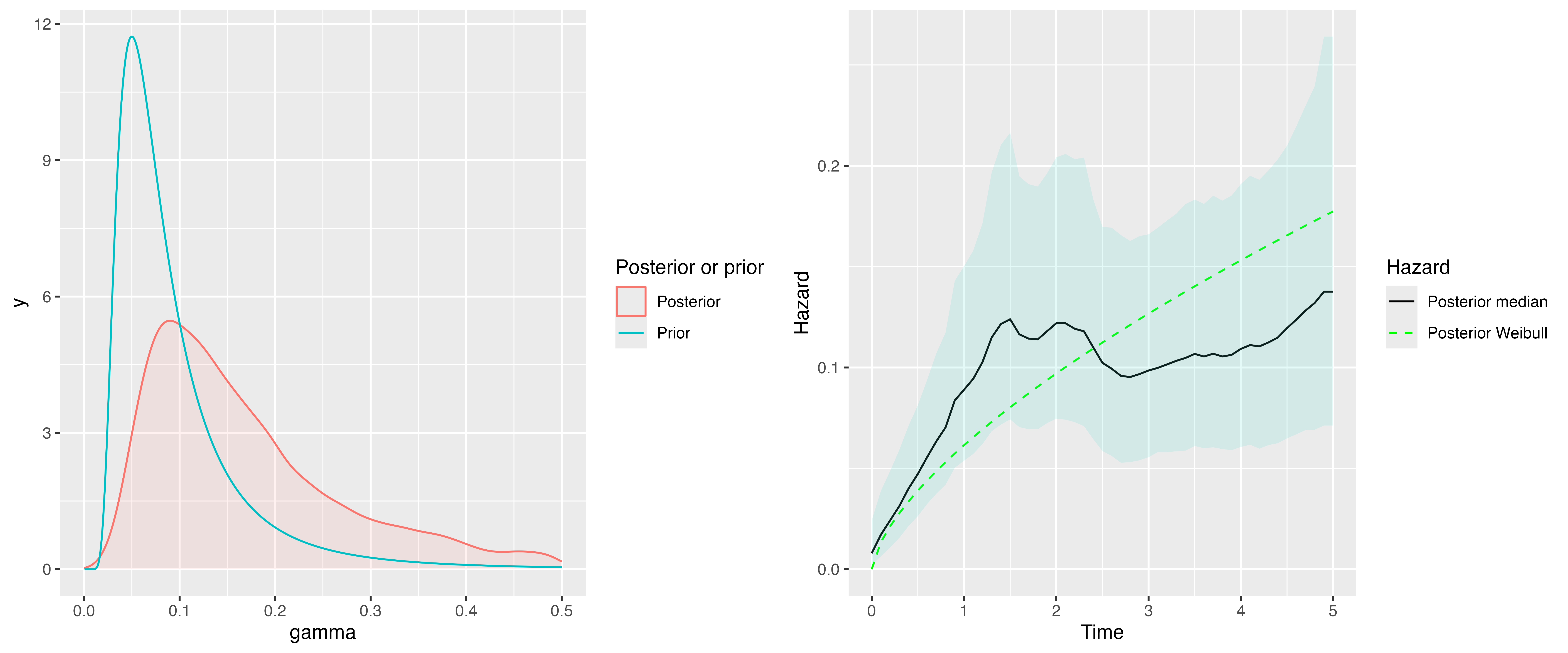}
         \caption{Grade 2}
         \label{fig:gbsg_grade_2_ou}
     \end{subfigure}
     \par\vspace{6pt}
     \begin{subfigure}[b]{\panelwidth}
         \centering
         \includegraphics[width=\textwidth]{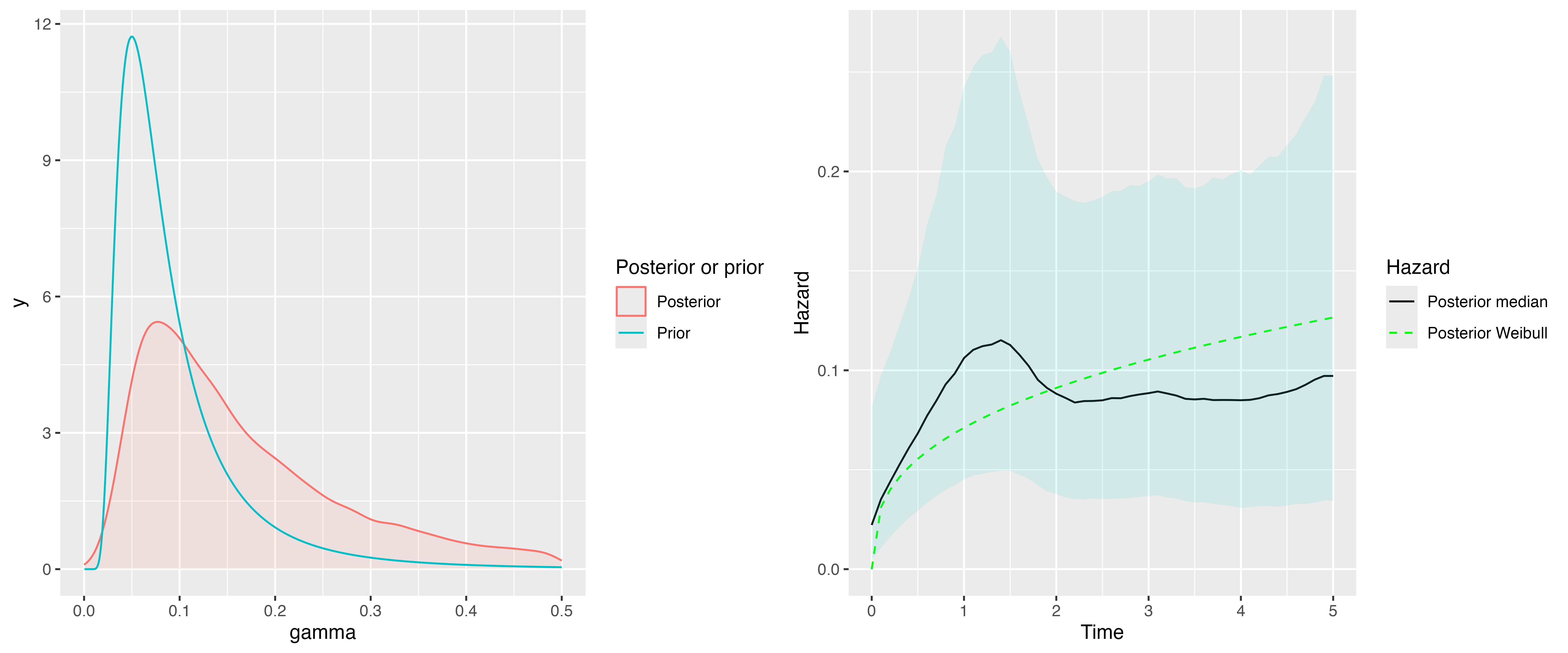}
         \caption{Grade 3}
         \label{fig:gbsg_grade_3_ou}
     \end{subfigure}
    \caption{Posterior results of the model based on the Ornstein-Uhlenbeck approach fitted to the GBSG data set, subject to stratification with respect to the cancer grade indicator. Left plot: A comparison of the kernel density estimates of the 10000 samples from the marginal posterior of $\gamma$ under the given model and the true marginal prior density of $\gamma$. The prior mean of $\gamma$ in this case is 0.1. Right plot: A plot of the posterior median baseline hazard curve (black solid curve), the corresponding 95\% credible interval (light blue shaded area) and the estimated Weibull hazard function obtained from the posterior median of the shape and scale parameters (green dashed line).}
     \label{fig:gbsg_ou}
\end{figure}

Figure \ref{fig:gbsg_ou} shows that the posterior samples of $\gamma$ favour larger values compared to the assigned prior of the same parameter for both grades. Based on the right plots,  the final posterior median hazard curves exhibit non-monotonic behaviour. Thus, this also signals that a Weibull baseline might not be suitable.

\section{Summary} \label{sec:summary}

In this article, a flexible Bayesian hazard model is proposed using a combination of the piecewise constant hazard form and a discretised diffusion prior. The method supplements the literature regarding the use of such priors with an underlying piecewise exponential model for survival modelling by employing the diffusion as a noise process to measure the deviation from a prior belief of the hazard form. Although motivated by a similar question as the stochastic perturbation approach by \citet{roberts2010latent}, the proposed method avoids the problematic traits of the former regarding stochastic differential equations with explosive solutions and instabilities, yielding the possibilities of incorporating more general prior beliefs of the baseline hazard functional form. It jointly estimates both the prior belief hazard and the corresponding flexible hazard model. It is also argued that using the proposed model, the information of the degree of deviation between the true underlying hazard and the prior belief is contained and can be summarised by the stationary variance of the O-U process. This is useful when one might be interested in checking if an explicit parametric proportional hazard model is adequate for the given data by a single quantity without resorting to a range of different residual plots.

The focus in this article has mainly been the proportional hazards model. The reason is to illustrate the ability of hazard functional form checking under the proposed method. However, the strategy is by no means restricted to such an assumption. The same idea can also be applied to fit a non-proportional hazard model by assuming a piecewise constant hazard form for the regression coefficients and specifying a discretised diffusion prior for these parameters. It is possible to use the same methodology to check if a prior belief of the functional form of the regression coefficients with respect to time is adequate for modelling the non-proportionality of a given covariate.

Finally, the current article has illustrated the methodology in the setting of overall survival as the proposed model is rather general. However, it is also possible to accommodate it to joint models with longitudinal components or the relative survival setting, where the literature on flexible modelling of the latter is more sparse, for example as a complement to the standard Cox-like model of \citet{perme2009approach} whenever the excess hazard itself is also of interest.

\bibliographystyle{chicago}
\bibliography{main}

@STRING{JRSSB = {{Journal of the Royal Statistical Society, Series B}}}

@STRING{Annals = {{The Annals of Statistics}}}

@STRING{BIOMETRIKA = {{Biometrika}}}

@Book{collett,
  author =	 {Collett, D.},
  title = 	 {{Modelling Survival Data in Medical Research}},
  publisher = 	 {Chapman \& Hall, London},
  year = 	 1994
}

@Article{coxsnell,
  author = 	 {Cox, D. R. and Snell, E. J.},
  title = 	 {A general definition of residuals},
  journal = 	 JRSSB,
  year = 	 1968,
  volume =	 30,
  pages =	 {248-275}
}

@MastersThesis{Tran2022,
  author = 	 {Tran, Jimmy .H.},
  title = 	 {{Relative {S}urvival {M}ethods. {T}heory, {A}pplications and {E}xtensions to {M}onitoring}},
  school = 	 {Department of Mathematics and Physics, University of Stavanger}, 
  year = 	 2022
}

@article{dickman2004regression,
  title={Regression models for relative survival},
  author={Dickman, Paul W and Sloggett, Andy and Hills, Michael and Hakulinen, Timo},
  journal={{Statistics in Medicine}},
  volume={23},
  number={1},
  pages={51--64},
  year={2004},
  publisher={Wiley Online Library}
}

@article{perme2009approach,
  title={An approach to estimation in relative survival regression},
  author={Perme, Maja Pohar and Henderson, Robin and Stare, Janez},
  journal={{Biostatistics}},
  volume={10},
  number={1},
  pages={136--146},
  year={2009},
  publisher={Oxford University Press}
}

@article{dickman2015Stata,
  title={{Estimating and Modeling Relative Survival}},
  author={Dickman, Paul W. and Coviello, Enzo},
  journal={{The Stata Journal}},
  volume={15},
  pages={186--215},
  year={2015},
}

@article{roberts2010latent,
author = {Gareth O. Roberts and Laura M. Sangalli},
title = {{Latent diffusion models for survival analysis}},
volume = {16},
journal = {{Bernoulli}},
number = {2},
publisher = {Bernoulli Society for Mathematical Statistics and Probability},
pages = {435 -- 458},
year = {2010},
doi = {10.3150/09-BEJ217},
URL = {https://doi.org/10.3150/09-BEJ217}
}

@article{aalen2004survival,
  title={Survival models based on the {O}rnstein-{U}hlenbeck process},
  author={Aalen, Odd O and Gjessing, H{\aa}kon K},
  journal={{Lifetime Data Analysis}},
  volume={10},
  number={4},
  pages={407--423},
  year={2004},
  publisher={Springer}
}

@article{hardcastle2025diffusion,
  title={Diffusion piecewise exponential models for survival extrapolation using {Piecewise} {Deterministic} {Monte} {Carlo}},
  author={Hardcastle, Luke and Livingstone, Samuel and Baio, Gianluca},
  journal={{arXiv preprint arXiv:2505.05932}},
  year={2025}
}

@incollection{oksendal2003stochastic,
  title={Stochastic differential equations},
  author={{\O}ksendal, Bernt},
  booktitle={{Stochastic differential equations: an introduction with applications}},
  pages={38--50},
  year={2003},
  publisher={Springer}
}

@article{michel2020forward,
  title={Forward event-chain {Monte} {Carlo}: {Fast} sampling by randomness control in irreversible {Markov} chains},
  author={Michel, Manon and Durmus, Alain and S{\'e}n{\'e}cal, St{\'e}phane},
  journal={{Journal of Computational and Graphical Statistics}},
  volume={29},
  number={4},
  pages={689--702},
  year={2020},
  publisher={Taylor \& Francis}
}

@article{bierkens2023sticky,
  title={Sticky {PDMP} samplers for sparse and local inference problems},
  author={Bierkens, Joris and Grazzi, Sebastiano and Meulen, Frank van der and Schauer, Moritz},
  journal={{Statistics and Computing}},
  volume={33},
  number={1},
  pages={8},
  year={2023},
  publisher={Springer}
}

@article{green1995reversible,
  title={Reversible jump {Markov} chain {Monte} {Carlo} computation and {Bayesian} model determination},
  author={Green, Peter J},
  journal={{Biometrika}},
  volume={82},
  number={4},
  pages={711--732},
  year={1995},
  publisher={Oxford University Press}
}

@book{platen2010numerical,
  title={Numerical solution of stochastic differential equations with jumps in finance},
  author={Platen, Eckhard and Bruti-Liberati, Nicola},
  volume={64},
  year={2010},
  publisher={Springer Science \& Business Media}
}

@article{tran2026cusum,
author = {Jimmy Huy Tran and Jan Terje Kvaløy and Hartwig Kørner},
title ={{Monitoring time to event in registry data using CUSUMs based on relative survival models}},

journal = {{Statistical Methods in Medical Research}},
volume = {35},
number = {3},
pages = {488-506},
year = {2026}
}

@article{therneau2015package,
  title={A package for survival analysis in {R}},
  author={Therneau, Terry and others},
  journal={{R package version}},
  volume={2},
  number={7},
  pages={2014},
  year={2015}
}

@book{Leimkuhler2015molecular,
title = "{Molecular Dynamics: With Deterministic and Stochastic Numerical Methods}",
author = "Benedict Leimkuhler and Charles Matthews",
year = "2015",
month = may,
day = "31",
doi = "10.1007/978-3-319-16375-8",
language = "English",
isbn = "978-3-319-16374-1",
series = "{Interdisciplinary Applied Mathematics}",
publisher = "Springer",
address = "United Kingdom",
}

@article{cox1972regression,
  title={Regression models and life-tables},
  author={Cox, David R},
  journal={{Journal of the Royal Statistical Society: Series B}},
  volume={34},
  number={2},
  pages={187--202},
  year={1972},
  publisher={Wiley Online Library}
}

@article{royston2002flexible,
  title={Flexible parametric proportional-hazards and proportional-odds models for censored survival data, with application to prognostic modelling and estimation of treatment effects},
  author={Royston, Patrick and Parmar, Mahesh KB},
  journal={{Statistics in Medicine}},
  volume={21},
  number={15},
  pages={2175--2197},
  year={2002},
  publisher={Wiley Online Library}
}

@article{lambert2009further,
  title={Further development of flexible parametric models for survival analysis},
  author={Lambert, Paul C and Royston, Patrick},
  journal={{The Stata Journal}},
  volume={9},
  number={2},
  pages={265--290},
  year={2009},
  publisher={SAGE Publications Sage CA: Los Angeles, CA}
}

@article{akaike1974new,
  title={A new look at the statistical model identification},
  author={Akaike, Hirotugu},
  journal={{IEEE Transactions on Automatic Control}},
  volume={19},
  number={6},
  pages={716--723},
  year={1974},
  publisher={Ieee}
}

@article{JSSv076i01,
   author = {Bob Carpenter and Andrew Gelman and Matthew Hoffman and Daniel Lee and Ben Goodrich and Michael Betancourt and Marcus Brubaker and Jiqiang Guo and Peter Li and Allen Riddell},
   title = {{Stan: A Probabilistic Programming Language}},
   journal = {{Journal of Statistical Software}},
   volume = {76},
   number = {1},
   year = {2017},
   issn = {1548-7660},
   pages = {1--32},
   doi = {10.18637/jss.v076.i01},
   url = {https://www.jstatsoft.org/index.php/jss/article/view/v076i01}
}

@article{hoffman2014no,
  title={{The No-U-Turn Sampler: Adaptively Setting Path Lengths in Hamiltonian Monte Carlo}},
  author={Hoffman, Matthew D and Gelman, Andrew},
  journal={{Journal of Machine Learning Research}},
  volume={15},
  number={1},
  pages={1593--1623},
  year={2014}
}

@article{friedman1982piecewise,
  title={Piecewise exponential models for survival data with covariates},
  author={Friedman, Michael},
  journal={{The Annals of Statistics}},
  volume={10},
  number={1},
  pages={101--113},
  year={1982},
  publisher={Institute of Mathematical Statistics}
}

@book{ibrahim2001bayesian,
  title={Bayesian survival analysis},
  author={Ibrahim, Joseph G and Chen, Ming-Hui and Sinha, Debajyoti},
  volume={2},
  year={2001},
  publisher={Springer}
}

@article{lazaro2021bayesian,
  title={Bayesian regularization for flexible baseline hazard functions in {Cox} survival models},
  author={Lazaro, Elena and Armero, Carmen and Alvares, Danilo},
  journal={{Biometrical Journal}},
  volume={63},
  number={1},
  pages={7--26},
  year={2021},
  publisher={Wiley Online Library}
}

@article{pena1998smoothcox,
  title={Smooth goodness-of-fit tests for the baseline hazard in {Cox}'s proportional hazards model},
  author={Pe{\~n}a, Edsel A},
  journal={{Journal of the American Statistical Association}},
  volume={93},
  number={442},
  pages={673--692},
  year={1998},
  publisher={Taylor \& Francis}
}

@article{pena1998smoothcomposite,
  title={Smooth goodness-of-fit tests for composite hypothesis in hazard based models},
  author={Pe{\~n}a, Edsel A},
  journal={{The Annals of Statistics}},
  volume={26},
  number={5},
  pages={1935--1971},
  year={1998},
  publisher={Institute of Mathematical Statistics}
}

@article{tran2026locally,
  title={{Locally adaptive step sizes for Hamiltonian Monte Carlo methods}},
  author={Tran, Jimmy Huy and Kleppe, Tore Selland and Bou-Rabee, Nawaf},
  journal={{arXiv preprint arXiv:2610.16506}},
  year={2026},
  url={https://arxiv.org/abs/2610.16506} 
}

@article{bou2025within,
  author  = {Bou-Rabee, Nawaf and Carpenter, Bob and
             Kleppe, Tore Selland and Liu, Sifan},
  title   = {{The {Within-Orbit Adaptive Leapfrog No-U-Turn Sampler}}},
  journal = {{Journal of Machine Learning Research}},
  volume  = {27},
  number  = {113},
  pages   = {1--64},
  year    = {2026},
  url     = {https://jmlr.org/papers/v27/25-1452.html}
}

@misc{ward_walnutpie_2026,
  author       = {Ward, Brian and Carpenter, Bob},
  title        = {{{walnutpie}: Within-orbit Adaptive Leapfrog
                  No-U-Turn Sampler}},
  howpublished = {\url{https://github.com/flatironinstitute/walnutpie}},
  note         = {Python package, version 0.0.3},
  year         = {2026}
}

\clearpage

\appendix

\section{Relevant alternatives of survival modelling using diffusions} \label{app:other_diffusions}
In this part of the appendix, the stochastic perturbation framework of \citet{roberts2010latent} and stationary distribution approach of \citet{hardcastle2025diffusion} are presented under the current context considered in this paper.
\subsection{Stochastic perturbation} \label{sec:stochastic_perturb}
Assume that one has a prior belief of the baseline hazard function denoted by $h_0^*$. The idea of stochastic perturbation by \citet{roberts2010latent} is to view this baseline hazard as a solution of the ordinary differential equation given as
\begin{equation*}
    \frac{dh_0^*(t)}{dt} = g(h_0^*(t)).
\end{equation*}
The simplest illustration is to consider a Gompertz baseline hazard of the form $h_0^*(t) = b \exp(a t)$, where $a$ is the shape parameter and $b$ is the scale parameter. Then, $\frac{dh_0^*(t)}{dt} = g(h_0^*(t)) = a h_0^*(t)$. By comparing to the definition of the stochastic differential equation, it is observed that one can include this prior belief into the diffusion model by letting $g$ correspond to the drift term itself, i.e.
$dY_t = a Y_t + \sigma dW_t$. Setting the absolute value of the solution of this SDE as the final baseline hazard $h_0$, one can interpret the model as a form of stochastic perturbation around the prior belief hazard function \citep{roberts2010latent}, which in this case is the Gompertz hazard.

Although the above strategy considers the absolute value of the resulting diffusion as $h_0$, the idea can be modified to fit into the framework of a piecewise constant hazard model. In particular, consider a situation where the baseline log-hazard function $\alpha_0(t)$ itself is a diffusion such that
\begin{equation} \label{eq:sde_stochastic_perturbation}
    d\alpha_{0_t} = \mu(\alpha_{0_t}) dt + \sigma dW_t,
\end{equation}
where $\mu$ incorporates the prior belief of the log-hazard. To find the suitable drift term for a given choice of $\alpha_0^*(t)=\log h_0^*(t)$, one can simply use the chain rule to obtain the following ordinary differential equation for the log-hazard:
\begin{equation*}
    \frac{d\alpha_0^*(t)}{dt} = \frac{1}{h_0^*(t)} \frac{dh_0^*(t)}{dt} = \frac{1}{h_0^*(t)} g(h_0^*(t))
\end{equation*}
Thus, based on a given choice of prior hazard function $h_0^*(t)$ such that the drift term is $g(h_0^*(t))$ in the hazard scale, the corresponding drift term in the log-hazard scale is $g(h_0^*(t)) / h_0^*(t)$. With the Gompertz hazard as the prior belief for the baseline log-hazard, one obtains $\mu(\alpha_{0_t}) = a$. The corresponding discretised diffusion based on \eqref{eq:sde_stochastic_perturbation} can then be used as a prior for $\Bar{\alpha}_k$ from \eqref{eq:piecewise_constant_log_haz_model}, leading to a prior where information from the previous time bands flows throughout the follow-up period. More specifically, if one is interested in the $\tau$-year survival under the assumption that $t'_{k}-t'_{k-1} = \Delta$ for all $k = 1, \dots, K$ with $\Delta = \tau / K$, the prior of $\Bar{\alpha}_k$ is expressed as follows after using the Euler-Maruyama discretisation from \eqref{eq:euler_maruyama}:
\begin{equation} \label{eq:prior_stochastic_perturbation}
    \Bar{\alpha}_k = \Bar{\alpha}_{k-1} + \mu(\Bar{\alpha}_{k-1})\Delta + \sigma\sqrt{\Delta}z_k, \, z_k \sim N(0,1)
\end{equation}
For the special case of $\Bar{\alpha}_1$, it is assumed that $\Bar{\alpha}_0$ comes from some specified distribution, e.g. a normal distribution with mean zero and a chosen standard deviation.

The given approach has a nice interpretation that if the observations deviate from the prior belief of the hazard function that is incorporated via the drift term, the volatility part is enabled to catch this deviation so that the resulting posterior hazard obtained is still flexible. In some sense, the proposed method is motivated by the same idea. However, there are some issues when applying the strategy above to the piecewise constant hazard model. Firstly, \citet{roberts2010latent} considered mostly situations where $h_0^*(t)$ is viewed as an autonomous ordinary differential equation so that $g$ can be solely written in terms of $h_0^*(t)$. For certain choices of the prior hazard, this might not be true in the log-hazard scale,
This might not always be an issue (see e.g. \citet{hardcastle2025diffusion} for use of time-varying drift terms in order to inform survival extrapolation), but could cause some problems in specific scenarios. A natural example is again the Weibull hazard. Letting $h_0^*(t) = a b t ^ {a-1}$, one can easily compute that $\frac{d\alpha_0^*(t)}{dt} = (a-1)/t$, which cannot be expressed only by $\alpha_0^*(t)$. It is also observed that the corresponding drift term in the log-hazard is problematic as it has a factor of $1/t$, leading to a non-Lipschitz drift term and issues at the first discretisation where one gets division by zero according to \eqref{eq:euler_maruyama} unless the time evaluated in the drift term is shifted. Although the proposed method is inspired by a similar motivation, it avoids the same problem and also includes a stable measure of how the posterior hazard deviates from the prior belief.

\begin{figure}[!tb]
     \centering
     \begin{subfigure}[b]{\panelwidth}
         \centering
         \includegraphics[width=\linewidth]{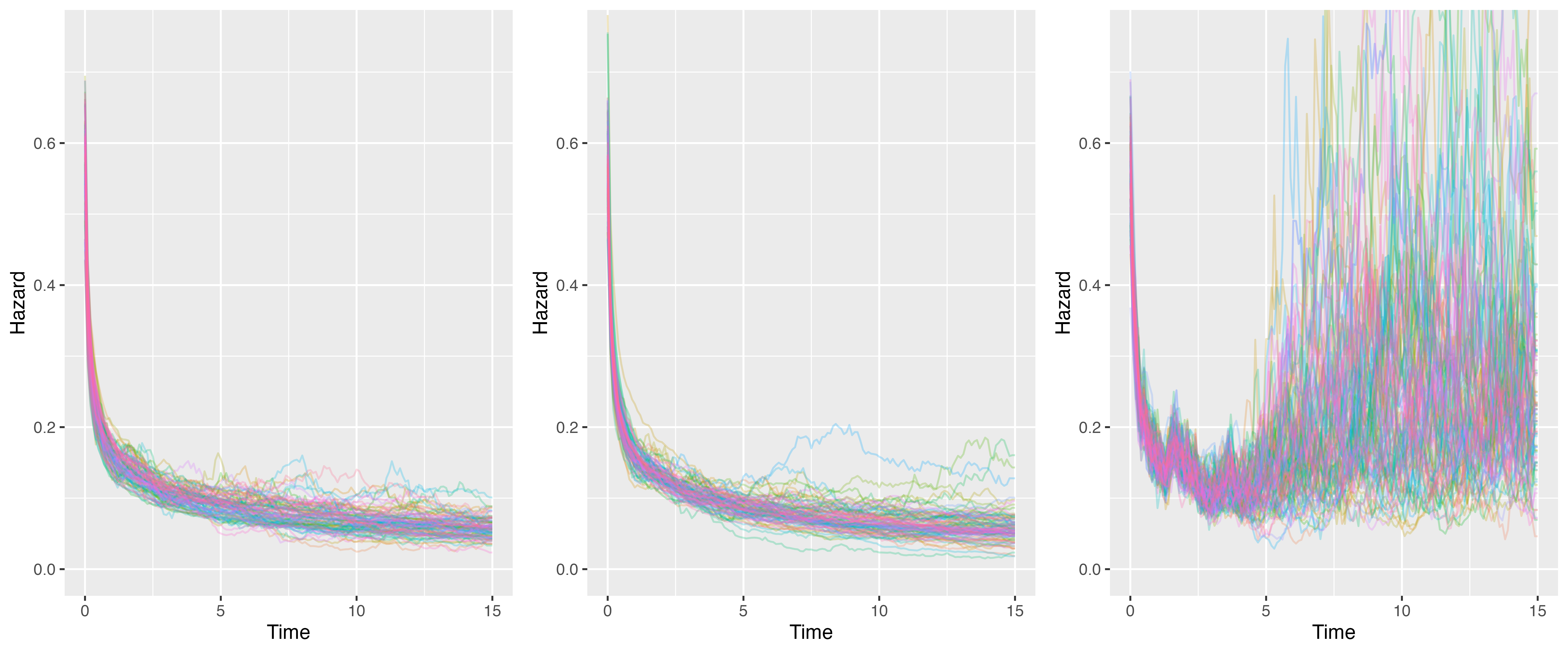}
         \caption{True Weibull scenario}
         \label{fig:comparison_true_weibull_sample_paths}
     \end{subfigure}
     \par\vspace{6pt}
     \begin{subfigure}[b]{\panelwidth}
         \centering
         \includegraphics[width=\linewidth]{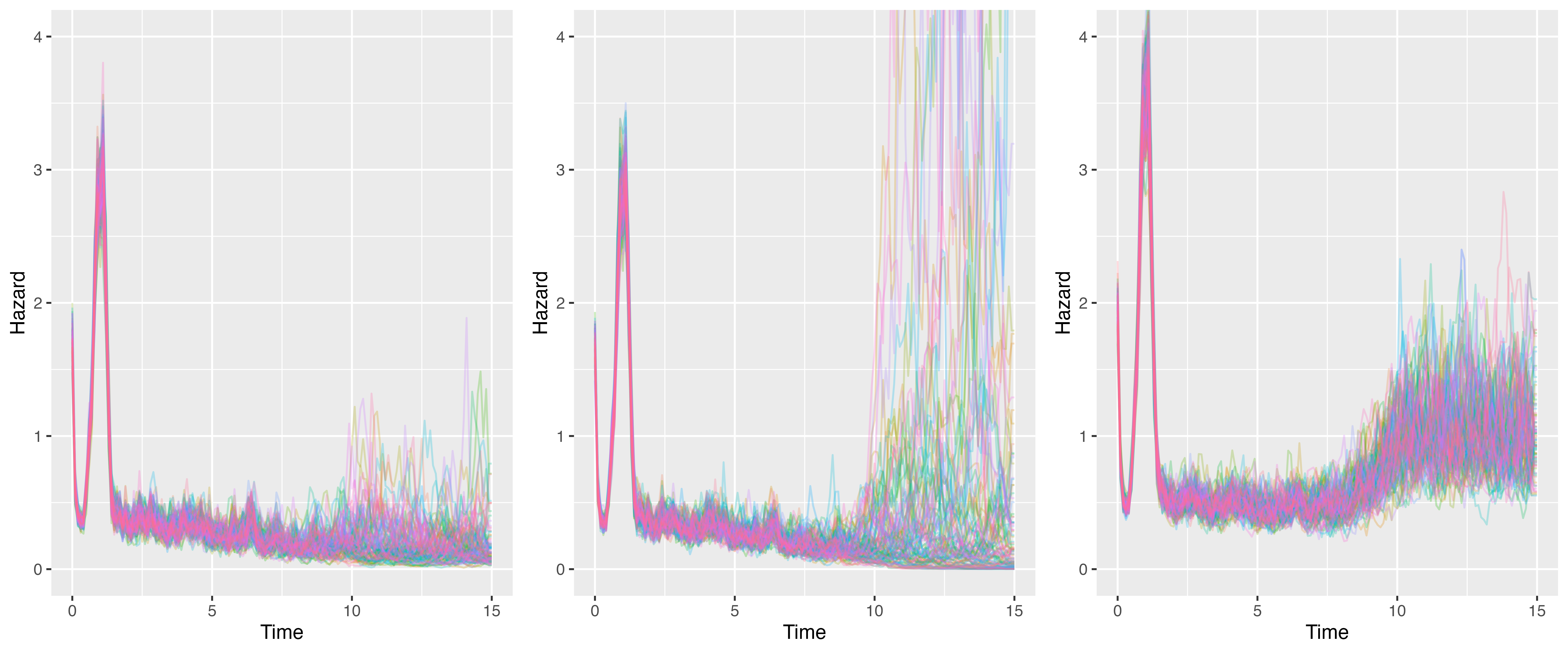}
         \caption{True Weibull mixture scenario}
         \label{fig:comparison_true_weibull_mixture_sample_paths}
     \end{subfigure}
     \caption{Comparison of 100 randomly chosen sample paths of the hazard under the three diffusion prior methods with the piecewise constant model. Left plot: The proposed method. Middle plot: Stochastic perturbation. Right plot: Stationary distribution/Langevin approach.}
     \label{fig:comparison_sample_paths}
\end{figure}

\subsection{Stationary distribution for survival extrapolation} \label{sec:surv_extrapolation}
The main interest of \citet{hardcastle2025diffusion} is to define a prior that informs survival extrapolation outside of the observation period. This matter is relevant when administrative censoring is observed, e.g. observations are censored due to the end of a study and the quantity of interest is the mean survival.

\citet{hardcastle2025diffusion} propose to integrate the desired behaviour of the long-term hazard through the Langevin diffusion. The diffusion specification is defined based on expert opinions while being weakly informative in the observation period where observed times are present. Using the formulation given in \eqref{eq:sde_langevin}, the relevant diffusion prior for the baseline log-hazard will be
\begin{equation} \label{eq:sde_langevin_prior}
    d\alpha_{0_t} = \frac{1}{2} \nabla \log \pi(\alpha_{0_t}) \sigma^2 dt + \sigma dW_t
\end{equation}
The prior information is then encoded through the stationary distribution of the diffusion, i.e. $\pi$. For instance, the O-U process is a special case when $\pi$ corresponds to the density of a normally distributed variable with mean $\mu$ and variance $\sigma^2/(2\theta)$. If this is the choice of $\pi$ based on expert opinions, the corresponding hazard function itself will have a log-normal stationary distribution.
More generally, for a given choice of $\pi$, the interpretation of the approach is that when the amount of data becomes too small and the extrapolation period starts, $\log h_0(t)$ is a random variable approximately distributed according to $\pi$. In other words, as $t \rightarrow \infty$, $\log h_0(t) \sim \pi$.  Under the simplified piecewise constant hazard model with a constant number of knots and knots locations, the prior of $\Bar{\alpha}_k$ using the discretised version of this diffusion becomes \eqref{eq:prior_stochastic_perturbation} with \begin{equation*}
    \mu(\Bar{\alpha}_{k-1}) = \frac{1}{2} \nabla \log \pi(\Bar{\alpha}_{k-1}) \sigma^2.
\end{equation*}

\section{Details regarding extension of the proposed model using a kinetic Langevin diffusion} \label{app:kinetic_langevin_approach}
\subsection{Computational details}
In general, the kinetic Langevin extends the overdamped Langevin mentioned before by introducing a velocity component $V_t$ together with the standard position $Y_t$. More specifically, the kinetic Langevin diffusion process is characterised by the following system of SDEs \citep{Leimkuhler2015molecular}:
\begin{align}
    dY_t &= V_t dt, \label{eq:kinetic_langevin_nr1}\\
    dV_t &= -c \nabla_Y U(Y_t) dt - \frac{1}{\kappa} V_t dt + \sqrt{2\frac{c}{\kappa}} dW_t. \label{eq:kinetic_langevin_nr2}
\end{align}
Here, $U(Y)$ is known as the potential energy function of the system and $\kappa$ is the inverse friction parameter. If $U(Y) := -\log \pi(Y)$, it is known that the $Y$-component of the corresponding kinetic Langevin diffusion has a stationary distribution represented by the probability density function $\pi$. In the one-dimensional setting, $c$ can be interpreted as the variance of the marginal stationary normal distribution of the velocity $V_t$, i.e. $V \sim N(0, c)$. Due to the additional inertia, the kinetic Langevin is usually less diffusive compared to the overdamped Langevin from before, and hence also the standard Ornstein-Uhlenbeck process.

To discretise the SDE from above, a common numerical scheme is the so-called BAOAB approach \citep{Leimkuhler2015molecular}. In the current setting, the B-step corresponds to a half-step update of the velocity while the A-step is a half-step update of the position. In addition, for a general $\pi$, the O-step is essentially just a similar step as \eqref{eq:ou_process_exact_transition_density}. Conditional on $Y_t$, one can observe from \eqref{eq:kinetic_langevin_nr2} that this equation is essentially an O-U process after some reparameterisation.

Based on the above, a potential extension from the previously proposed method is to use an Ornstein-Uhlenbeck-type diffusion under the kinetic Langevin SDE. Let $\pi$ correspond to the probability density function of a normally distributed variable with mean zero and variance $\omega$. Then, the marginal stationary distribution of the position $Y_t$ will  be $N(0, \omega)$ and  $\nabla_Y U(Y_t) = -Y_t/\omega$. Consequently, Equation \eqref{eq:kinetic_langevin_nr2} reduces to
\begin{equation} \label{eq:kinetic_langevin_ou_nr2}
    dV_t = \frac{c}{\omega} Y_t dt - \frac{1}{\kappa} V_t dt + \sqrt{2\frac{c}{\kappa}} dB_t.
\end{equation}
Given the current state $(Y_t, V_t)$, a discretisation step of step size $\Delta$ to obtain $(Y_{t+\Delta}, V_{t+\Delta})$ using the BAOAB-scheme for this particular setting can be summarised as follows:
\begin{align}
    \text{B}&: V_{t + \Delta / 2} = V_t + \frac{\Delta}{2} c \nabla U(Y_t) = V_t - \frac{\Delta c}{2 \omega} Y_t, \\
    \text{A}&: Y_{t + \Delta / 2} = Y_t + \frac{\Delta}{2} V_{t + \Delta / 2}, \\
    \text{O}&: V_{t + \Delta / 2}^* = \exp(-\Delta / \kappa) V_{t + \Delta / 2} + \sqrt{c(1 - \exp(-2\Delta / \kappa))} Z_{t + \Delta/2},\\
    \text{A}&: Y_{t + \Delta} = Y_{t + \Delta / 2} + \frac{\Delta}{2} V_{t + \Delta / 2}^*, \\
    \text{B}&: V_{t + \Delta} = V_{t + \Delta / 2}^* - \frac{\Delta c}{2 \omega} Y_{t+\Delta}.
\end{align}
The proposed extension is finalised by letting the noise process term $\epsilon_k$ of \eqref{eq:proposed_prior_nr1} correspond to the position part of the given discretised kinetic Langevin diffusion. The new proposed model will retain some of the former interpretations from the standard O-U case, e.g. the correspondence between $\gamma$ and $\omega$, where both represent the same underlying quantity in these two settings. However, due to the introduction of the velocity, the current diffusion process is now governed by three parameters in contrast to the standard O-U scenario, which only requires two parameters. One also needs to extend and store the velocity dimension as the next state depends on the current velocity. However, it is this fact, which can be seen as a sort of partial velocity refresh, that makes the sample paths of the kinetic Langevin diffusion less ragged than the standard O-U process, given that $\gamma$ from the standard O-U formulation and $\omega$ from the kinetic Langevin framework have the same prior distribution.

\begin{figure}[!tb]
    \centering
    \includegraphics[width=\panelwidth]{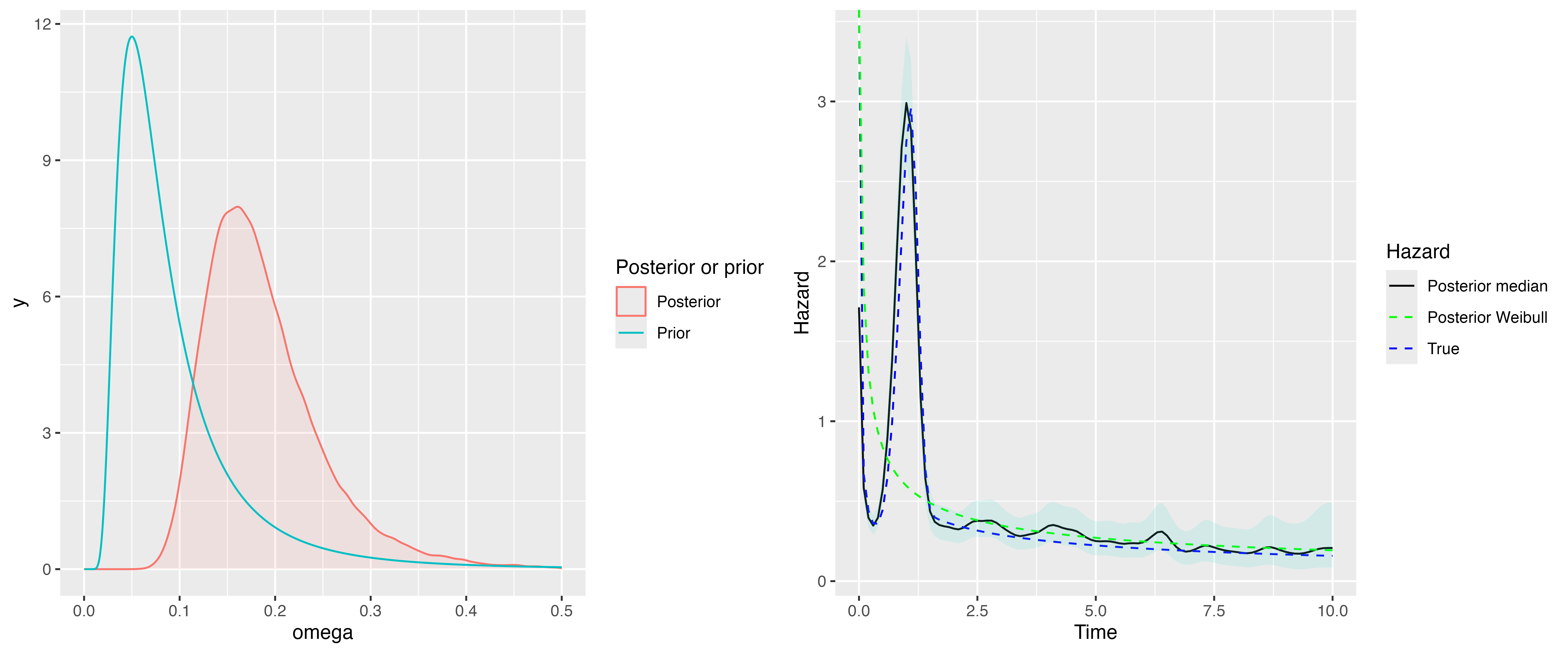}
    \caption{Left plot: A comparison of the kernel density estimates of the 100000 samples from the marginal posterior of $\omega$ under the given model and the true marginal prior density of $\omega$ using the kinetic Langevin approach. The prior mean of $\omega$ is 0.1 in this case. Right plot: A plot of the posterior median baseline hazard curve (black solid curve), the corresponding 95\% credible interval (light blue shaded area) and the true hazard function, which is a mixture of two Weibull hazards (blue dashed line), that the observations are simulated from and the estimated Weibull hazard function obtained from the posterior median of the shape and scale parameters (green dashed line).}
    \label{fig:true_weibull_mixture_example_kinetic_langevin_ou_nr1}
\end{figure}

\subsection{Concrete illustration examples of the kinetic Langevin model using the Weibull mixture scenario}
To illustrate the difference between the method presented in Section \ref{sec:flexible_hazard_ou} and the current approach with kinetic Langevin, the Weibull mixture scenario represented by \eqref{eq:weibull_haz_mixture} is now revisited. If a standard Weibull baseline hazard is specified for $h_0^*$, priors for $\omega$, $\kappa$, $c$, $\beta_j$, $a$ and $b$ are required to fit the defined model. The following set of priors is specified for the mentioned parameters:
\begin{itemize}
    \item $\omega \sim \text{InvGamma}(3, 0.2)$
    \item $\kappa \sim \text{InvGamma}(3, 0.2)$
    \item $c \sim \text{InvGamma}(3, 0.2)$
    \item $\beta_j \sim N(0, 1)$, $j = 1, \dots, p$
    \item $a \sim \text{Exponential}(1)$
    \item $b \sim \text{Exponential}(1)$
\end{itemize}
With this setting, the prior mean of the stationary variance of the position will be 0.1 and comparable to the example considered in Figure \ref{fig:true_weibull_mixture_example_ou_nr1}. The same prior is also used for $\kappa$ and $c$, assuming therefore a priori that the absolute value of the velocity is rather small via $c$ and letting the system be closer to the overdamped regime similar to the standard Ornstein-Uhlenbeck approach. From Figure \ref{fig:true_weibull_mixture_example_kinetic_langevin_ou_nr1}, one can observe that the posterior median hazard curve and the corresponding 95\% credible interval bands are much less volatile and more smooth compared to the resulting model in Figure \ref{fig:true_weibull_mixture_example_ou_nr1}, even if the prior stationary distribution of the discretised noise process is the same in both setups.
Also, a comparable result is obtained when setting the scale parameter of the inverse gamma prior of $\omega$ to 0.02. These results have therefore been omitted.  Overall, if a smoother posterior median hazard curve is desirable, the kinetic Langevin approach might be a suitable approach, subject to some additional memory requirement and computations via the BAOAB discretisation scheme.

\section{Alternative strategy for hazard checking with a mixture prior for the O-U stationary variance} \label{app:mixture_prior_ou_variance}

In Section \ref{sec:hazard_checking_strategy}, instead of just comparing the posterior mean of $\gamma$ versus the prior mean directly, another alternative strategy based on a mixture prior is discussed. The strategy tries to balance the trade-off between a narrow prior close to 0 for the purpose of detecting baseline hazard deviation and a wide prior with enough mass at moderate values of $\gamma$ to allow for more flexible shapes. In this part of the appendix, more details regarding this approach are provided.

Let again $D \sim \text{Bernoulli}(w)$ where $w = P(D=1)$. Then, let $\gamma \mid D = 0 \sim F_{D=0}(\gamma)$ and $\gamma \mid D = 1 \sim F_{D=1}(\gamma)$. Here, $F_{D=0}(\gamma)$ should represent a distribution that is narrow with most of the mass around the neighbourhood of zero. In contrast, $F_{D=1}(\gamma)$ corresponds to the distribution of the wider component with enough mass for larger values of $\gamma$. Naturally, one would therefore assume that if $\gamma$ is large, the probability of coming from $F_{D=1}$ should also be large. Because $\gamma$ is associated with the hazard deviation that is of interest, a larger probability of $D = 1$ also corresponds to a stronger belief towards a significant hazard deviation. If $p(\gamma \mid D = 0)$ and $p(\gamma \mid D = 1)$ denote the corresponding densities of each component, Bayes's rule gives
\begin{equation*}
    P(D = 1\mid \gamma) = \frac{p(\gamma \mid D = 1) P(D = 1)}{p(\gamma \mid D = 0) P(D = 0) + p(\gamma \mid D = 1) p(D = 1)}.
\end{equation*}
With $w = P(D=1) = P(D=0) = 0.5$, this simply reduces to
\begin{equation} \label{eq:prob_wide}
R(\gamma) = P(D = 1\mid \gamma) = \frac{p(\gamma \mid D = 1)}{p(\gamma \mid D = 0) + p(\gamma \mid D = 1)}.
\end{equation}
Instead of working directly with the binary variable $D$, the corresponding prior of $\gamma$ used for HMC purposes is just $p(\gamma) = 0.5 p(\gamma \mid D = 0) + 0.5 p(\gamma \mid D = 1)$. Next, fitting the proposed model produces samples of $p(\gamma \mid \text{data})$. Then, another potential quantity that can be used to classify if the given data set is generated by a hazard that deviates from the prior belief of the baseline hazard form is $P(D = 1 \mid \text{data})$:
\begin{equation*}
    P(D = 1 \mid \text{data}) = \int P(\gamma, D=1 \mid \text{data}) d\gamma = \int P(D = 1 \mid \gamma, \text{data}) p(\gamma \mid \text{data}) d\gamma.
\end{equation*}
Because the data only depend on $D$ through $\gamma$, $D$ does not add any additional information regarding the data through the likelihood if $\gamma$ is known. Thus, $P(D = 1 \mid \gamma, \text{data}) = P(D = 1 \mid \gamma)$ and
\begin{equation*}
    \begin{split}
        P(D = 1 \mid \text{data}) &= \int P(D = 1 \mid \gamma) p(\gamma \mid \text{data}) d\gamma \\
        &= \int R(\gamma) p(\gamma \mid \text{data}) d\gamma  \\
        &= \mathbb E_{\gamma \mid \text{data}}(R(\gamma) \mid \text{data})
    \end{split}
\end{equation*}
from \eqref{eq:prob_wide}. A simple estimator of this probability is therefore
$\sum_{s=1}^{s^*} R(\gamma_s) / s^*$ with $\gamma_s$ being a given draw from the posterior of $\gamma$. For functional form checking of the baseline hazard, an intuitive rule is to classify a situation as detection of deviation if this probability is above a given threshold, e.g. 0.5. The Bayes factor based on the odds of the component indicator $D$ can also be calculated as
\begin{equation*}
\begin{split}
    \text{BF} &= \frac{P(D=1 \mid \text{data}) / P(D=0 \mid \text{data})}{P(D=1) / P(D=0)} \\
    &= \frac{\mathbb E_{\gamma \mid \text{data}}(R(\gamma) \mid \text{data}) / (1 - \mathbb E_{\gamma \mid \text{data}}(R(\gamma) \mid \text{data}))}{w / (1-w)} \\
    &= \mathbb E_{\gamma \mid \text{data}}(R(\gamma) \mid \text{data}) / (1 - \mathbb E_{\gamma \mid \text{data}}(R(\gamma) \mid \text{data})),
\end{split}
\end{equation*}
given that $w = 0.5$ as assumed in the current setting.

Regarding the potential combinations of the narrow and wide components, the following approach can be used to choose the components: First, it is convenient to choose a combination such that $R(\gamma) \rightarrow 1$ when $\gamma$ increases. It might be tempting to choose a very narrow prior close to zero such as an exponential distribution with rate 1000 together with e.g. $\text{InvGamma(3, 0.2)}$ that has been used solely in the main text. However, this will create a prior distribution that is multimodal. If this behaviour is too strong, current HMC methods that work with Stan directly will struggle to jump between the modes. Thus, it is crucial to balance this trade-off and check that the chosen combination does not create a valley between the two modes that is too separable such that the chains do not transition between modes. For simplicity, such a potential choice of the prior is $\gamma \mid D=0 \sim \text{Exponential}(1000)$ and $\gamma \mid D=1 \sim \text{Exponential}(10)$. This leads to $R(\gamma)$ being monotonically increasing with respect to $\gamma$. In the original scale of $\gamma$, the corresponding choice also induces a prior that is unimodal. However, as HMC works in an unconstrained space, the corresponding density of $\log \gamma$ is bimodal. Although there is a clear sign of multimodality, the valley is not too deep so that transitions between modes still occur within a given chain. Together with the potential funnel effects induced by the exponential distribution, locally adaptive step size HMC methods like WALNUTS \citep{bou2025within} can be applied to reduce the arising issues. For the upcoming examples, the WALNUTS implementation in the Python package \texttt{walnutpie}, which also works with models written in Stan, is therefore used to sample from the model with the mixture prior.

Finally, if computational resources are not an issue, one can also tune the threshold to achieve e.g. a 5\% false alarm probability by fitting the model to the original data set, simulating a number of data sets based on the prior belief hazard by using the posterior mean or median of $\psi$ based on the original data set and refitting the model to these simulated data sets. Computing an estimate of $\mathbb E_{\gamma \mid \text{data}}(R(\gamma) \mid \text{data})$ for each of these scenarios, the 5\% upper quantile of these values is the threshold used to achieve the desired false alarm probability.

\section{Further simulation results from Section 3} \label{app:add_figures}
This section presents further simulation results mentioned in the main text. In addition, the mixture prior strategy for $\gamma$ is also explored, and comparison to the standard and simple choice considered in the main text is provided.
\subsection{Varying degree of non-Weibull using the standard strategy}
\begin{figure}[!tb]
     \centering
     \begin{subfigure}[b]{\panelwidth}
         \centering
         \includegraphics[width=\textwidth]{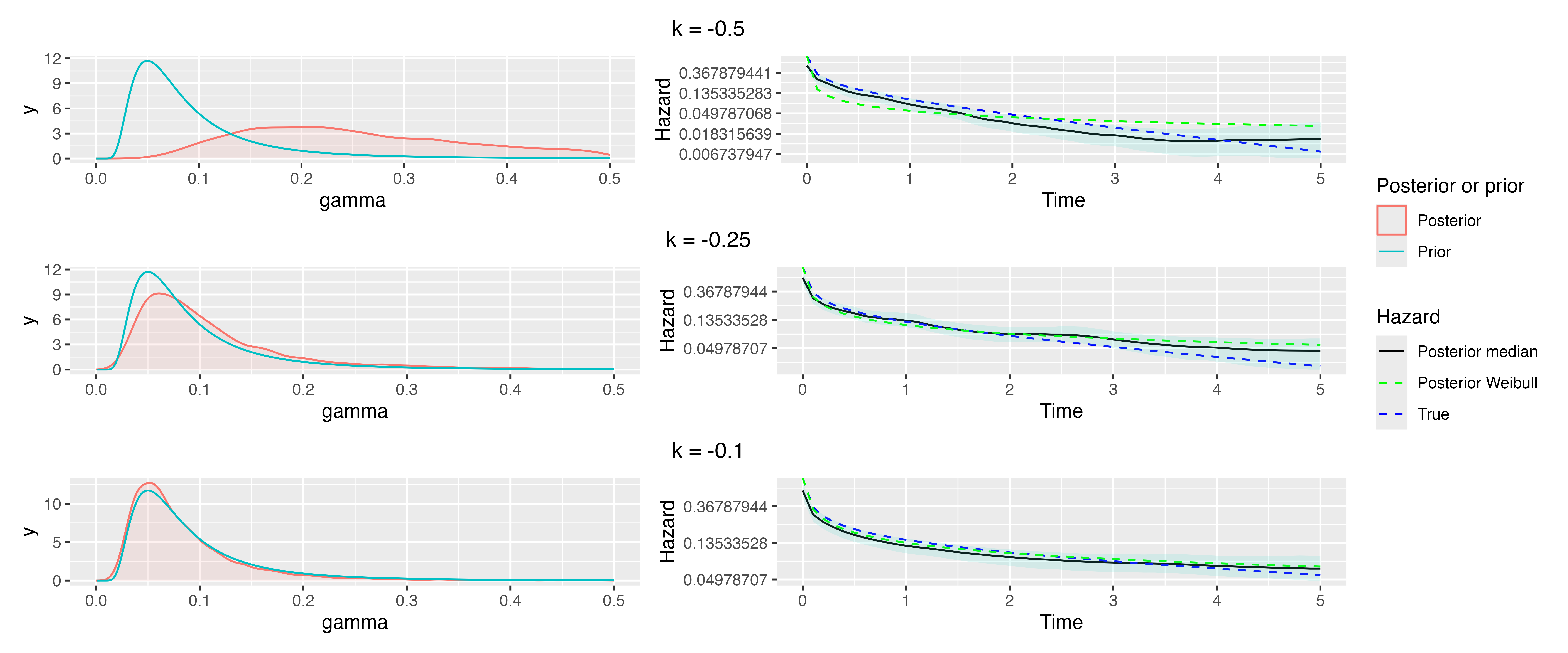}
         \caption{Negative values of $k$}
         \label{fig:small_sample_size_varying_degree_non_weibull_5_year_negative_k_OU}
     \end{subfigure}
     \par\vspace{6pt}
     \begin{subfigure}[b]{\panelwidth}
         \centering
         \includegraphics[width=\textwidth]{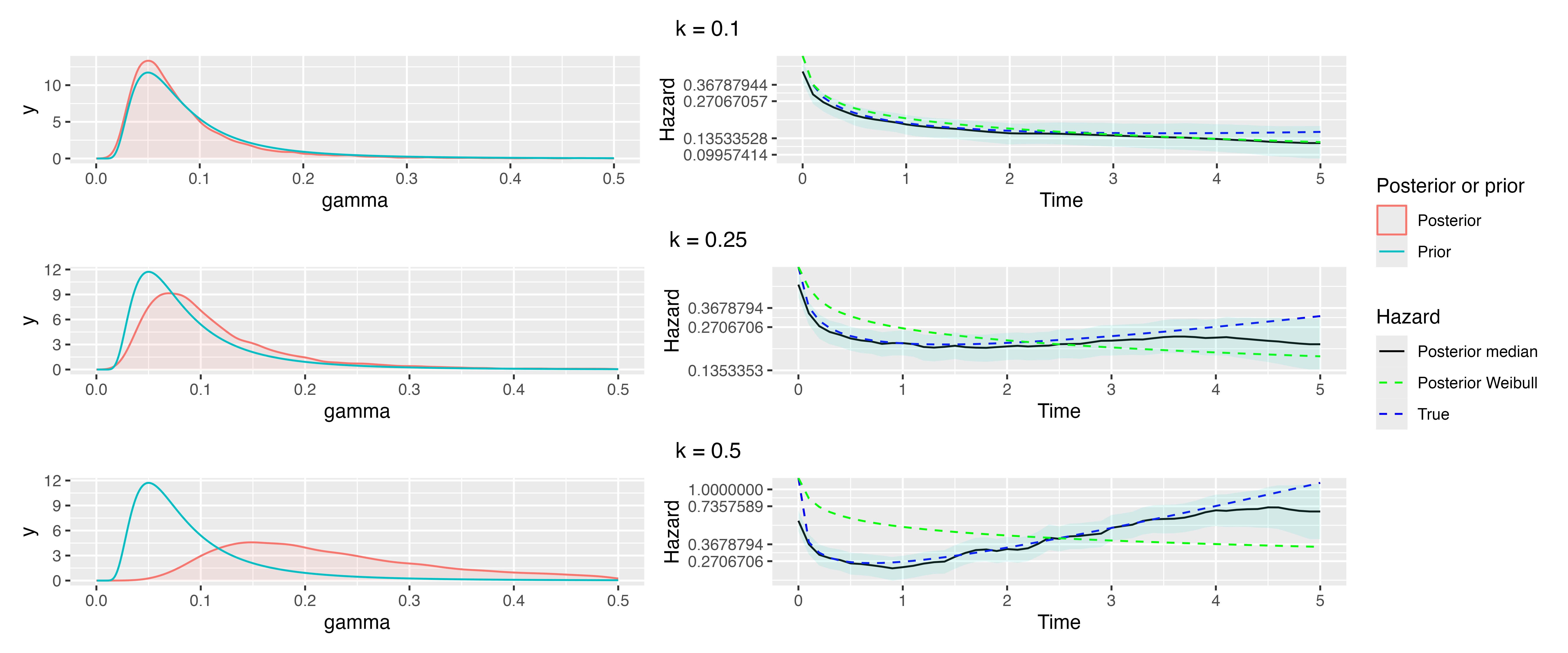}
         \caption{Positive values of $k$}
         \label{fig:small_sample_size_varying_degree_non_weibull_5_year_positive_k_OU}
     \end{subfigure}
     \caption{Results of the Ornstein-Uhlenbeck approach when the true underlying hazard is given by \eqref{eq:varying_degree_deviation_weibull} for a range of values of $k$. The 5-year survival scenario is considered here. The number of observations is set to 5000. Left plot: A comparison of the kernel density estimates of the 10000 samples from the marginal posterior of $\gamma$ under the given model and the true marginal prior density of $\gamma$. The prior mean of $\gamma$ is 0.1 in this case. Right plot: A plot of the posterior median baseline hazard curve (black solid curve), the corresponding 95\% credible interval (light blue shaded area), the true hazard function defined by \eqref{eq:varying_degree_deviation_weibull} (blue dashed line) that the observations are simulated from and the estimated Weibull hazard function obtained from the posterior median of the shape and scale parameters (green dashed line). Here, the y-axis is plotted in log-scale. }
     \label{fig:small_sample_size_varying_degree_non_weibull_5_year_OU}
\end{figure}

In Section \ref{sec:further_sims}, it is observed that the final posterior median hazard curve begins to deviate from the true curve after five years of survival. This is due to the lack of events during the later follow-up period. Therefore, a similar simulation is performed in which observations are administratively censored after five years of follow-up. Figure \ref{fig:small_sample_size_varying_degree_non_weibull_5_year_OU} shows that the two curves are now comparable throughout the observation period.
\begin{figure}[!tb]
     \centering
     \begin{subfigure}[b]{\panelwidth}
         \centering
         \includegraphics[width=\textwidth]{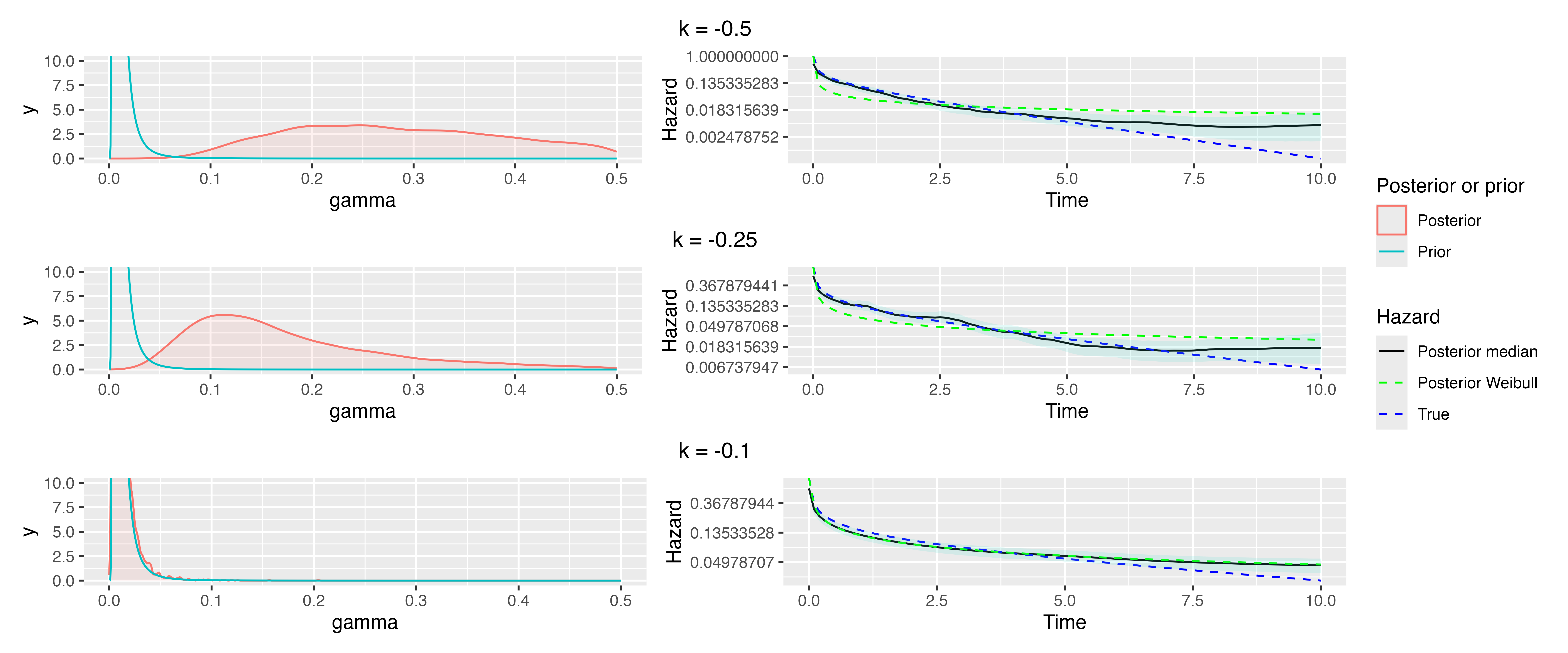}
         \caption{Negative values of $k$}
         \label{fig:small_sample_size_varying_degree_non_weibull_10_year_negative_k_OU_prior_mean_0_01}
     \end{subfigure}
     \par\vspace{6pt}
     \begin{subfigure}[b]{\panelwidth}
         \centering
         \includegraphics[width=\textwidth]{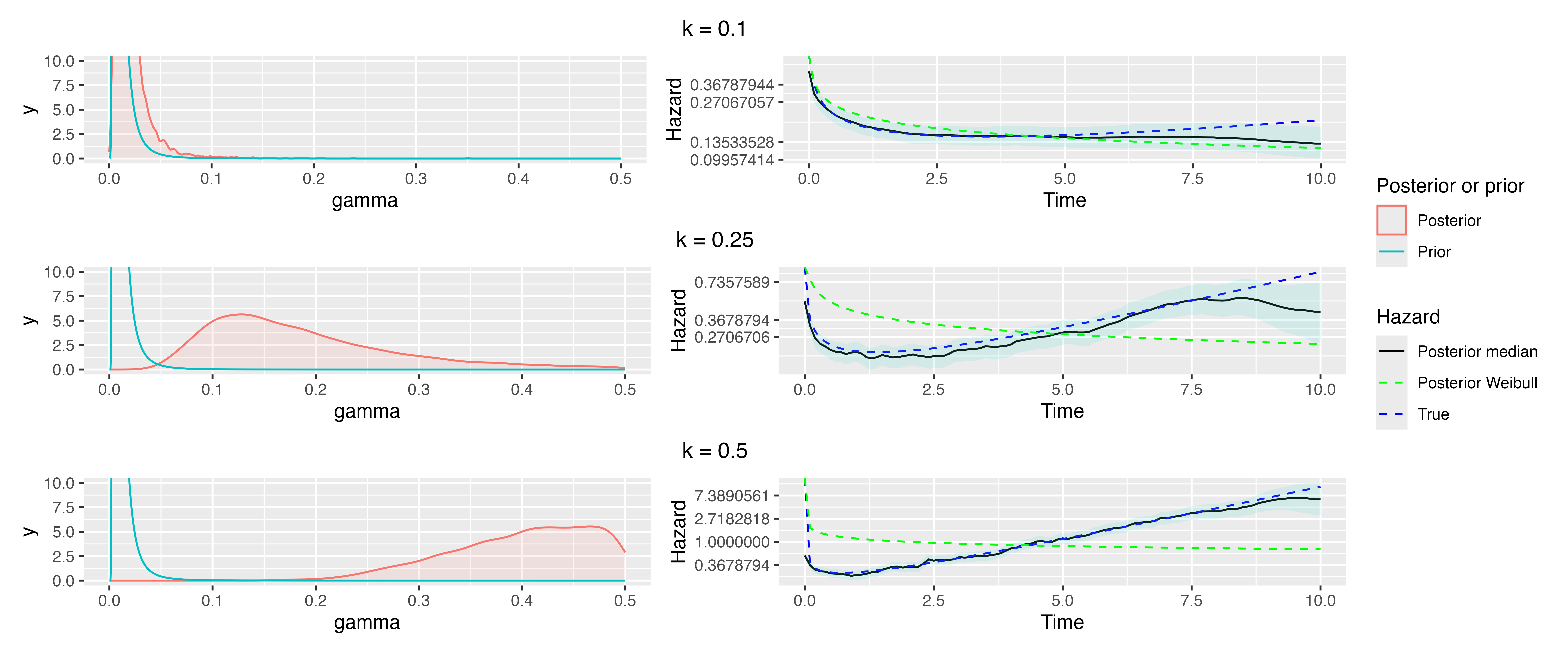}
         \caption{Positive values of $k$}
         \label{fig:small_sample_size_varying_degree_non_weibull_10_year_positive_k_OU_prior_mean_0_01}
     \end{subfigure}
     \caption{Results of the Ornstein-Uhlenbeck approach when the true underlying hazard is given by \eqref{eq:varying_degree_deviation_weibull} for a range of values of $k$. The 10-year survival scenario is considered here. The number of observations is set to 5000. Left plot: A comparison of the kernel density estimates of the 10000 samples from the marginal posterior of $\gamma$ under the given model and the true marginal prior density of $\gamma$. The prior mean of $\gamma$ is 0.01 in this case. Right plot: A plot of the posterior median baseline hazard curve (black solid curve), the corresponding 95\% credible interval (light blue shaded area), the true hazard function defined by \eqref{eq:varying_degree_deviation_weibull} (blue dashed line) that the observations are simulated from and the estimated Weibull hazard function obtained from the posterior median of the shape and scale parameters (green dashed line). Here, the y-axis is plotted in log-scale. }
     \label{fig:small_sample_size_varying_degree_non_weibull_10_year_OU_prior_mean_0_01}
\end{figure}

Recall that for detecting hazard deviation, Table \ref{tab:posterior_mean_gamma} shows that a smaller prior mean of $\gamma$ leads to more scenarios of the posterior mean being larger than the prior mean (and therefore also yields larger false alarm rate under the current strategy). Increasing the prior mean gives less false alarm, but also fewer detections if the true deviation is rather small like when $k=\pm 0.1$. Therefore, from the perspective of hazard functional form checking, the prior mean must be small in order to detect smaller, but significant deviations more frequently. However, from Figure \ref{fig:small_sample_size_varying_degree_non_weibull_10_year_OU_prior_mean_0_01}, one can also observe a potential issue arising with such a choice. Note how the final posterior median hazard follows the estimated posterior Weibull curve much more compared to the scenario in Figure \ref{fig:small_sample_size_varying_degree_non_weibull_10_year_OU} where the prior mean is 0.1. This is an example where setting a small prior mean makes the strategy detect the true deviation more frequently, but the prior of $\gamma$ is too tight such that the parameter cannot move towards even larger values that are needed to capture the true shape more precisely. Therefore, the resulting median hazard curve is slightly inaccurate. The alternative approach of choosing a mixture prior for $\gamma$ tries to alleviate this issue so that the resulting model provides both similar detection power while retaining some of the benefits of a prior that allows for larger values.

\subsection{Varying degree of non-Weibull using the mixture prior strategy}

\begin{table}[!b]
\centering
\setlength{\tabcolsep}{4pt}
\renewcommand{\arraystretch}{0.9}
\resizebox{\columnwidth}{!}{%
\begin{tabular*}{61em}{@{\extracolsep{\fill}}lcc}
\toprule
 & \multicolumn{2}{c}{Average $P(D = 1 \mid \text{data})$ (proportion of $P(D = 1 \mid \text{data})$ > 0.5)} \\
\cmidrule(lr){2-3}
Scenario & $n = 1\,000$ & $n = 5\,000$ \\
\midrule
True Weibull & 0.471 (0.249) & 0.378 (0.096) \\
\addlinespace[2pt]
Non-Weibull ($k = -0.1$) & 0.580 (0.608) & 0.903 (0.980) \\
\addlinespace[2pt]
Non-Weibull ($k = 0.1$) & 0.659 (0.765) & 0.976 (0.997) \\
\bottomrule
\end{tabular*}%
}
\caption{Results of $P(D = 1 \mid \text{data})$ across 1000 simulated data sets for a range of simulation scenarios. For each data set, 10 independent chains with 2500 iterations for both the warmup and sampling period are simulated using \texttt{walnutpie} \citep{ward_walnutpie_2026}. The prior of $\gamma$ is an equal weight mixture of $\text{Exponential}(1000)$ and $\text{Exponential}(10)$. The priors of the remaining parameters are the same as in the previous examples. The true Weibull scenario corresponds to a situation where the true underlying hazard matches with the prior belief. Only band-average approach is considered in this example. The knot spacing is set to 0.1. }
\label{tab:prob_wide_gamma}
\end{table}

Now, simulation experiments related to the mixture prior approach are performed. First, a similar exercise of checking the detection rate under the threshold of 0.5 is executed. Table \ref{tab:prob_wide_gamma} displays the results of the average $P(D = 1 \mid \text{data})$ across 1000 simulated data sets for the correctly specified and small deviation scenarios. It is observed that the detection rate is comparable to the standard strategy of posterior mean versus prior mean of $\gamma$ with $\text{InvGamma}(3, 0.02)$ as prior, especially after calibration of the threshold for the situation of $n=1000$ and $k = -0.1$.

\begin{figure}[!tb]
     \centering
     \begin{subfigure}[b]{\panelwidth}
         \centering
         \includegraphics[width=\textwidth]{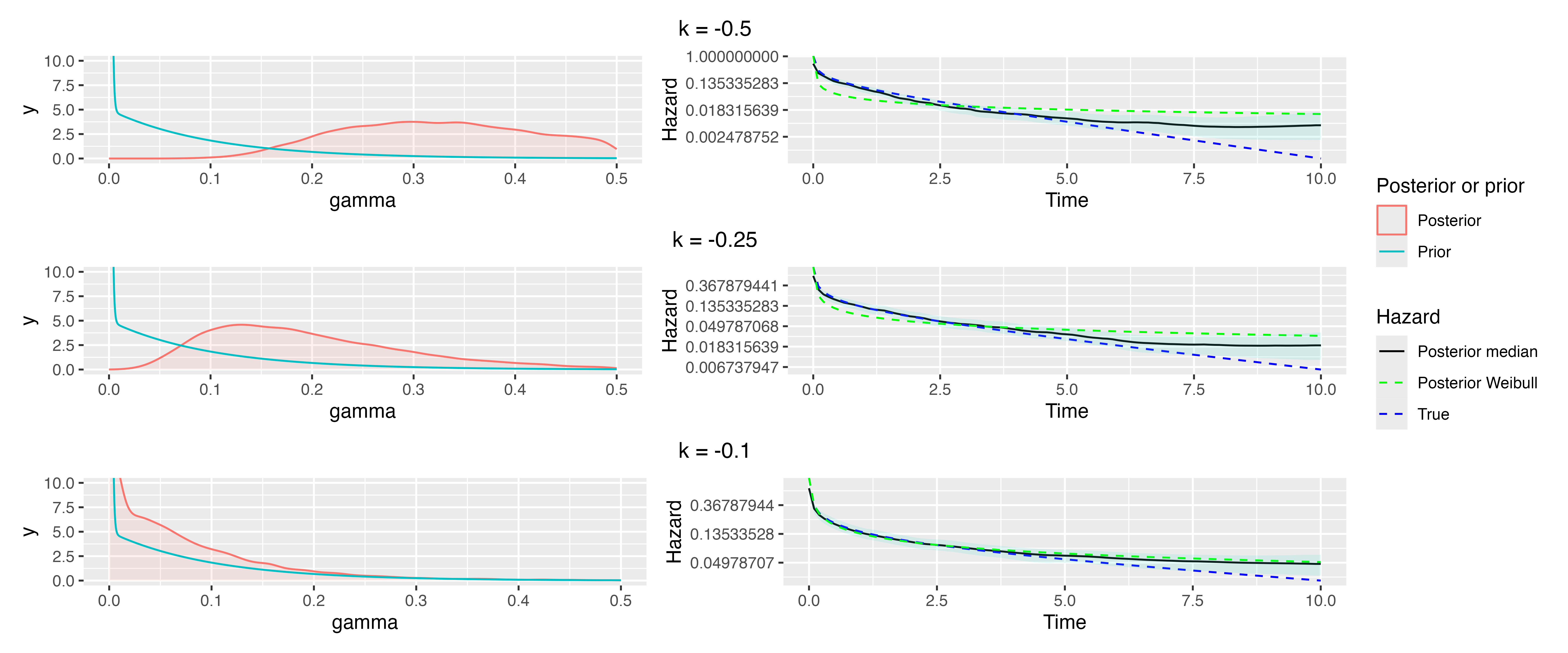}
         \caption{Negative values of $k$}
         \label{fig:walnuts_small_sample_size_varying_degree_non_weibull_10_year_negative_k_OU}
     \end{subfigure}
     \par\vspace{6pt}
     \begin{subfigure}[b]{\panelwidth}
         \centering
         \includegraphics[width=\textwidth]{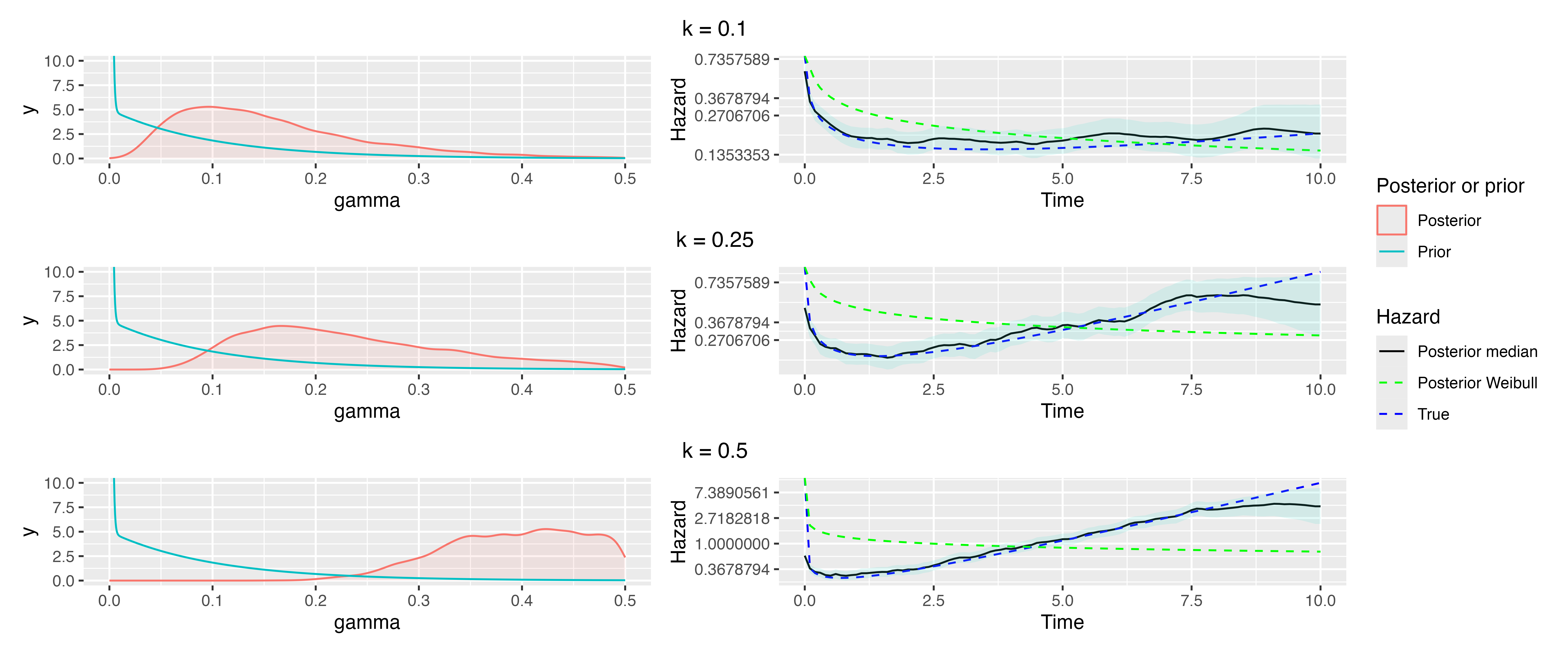}
         \caption{Positive values of $k$}
         \label{fig:walnuts_small_sample_size_varying_degree_non_weibull_10_year_positive_k_OU}
     \end{subfigure}
     \caption{Results of the Ornstein-Uhlenbeck approach when the true underlying hazard is given by \eqref{eq:varying_degree_deviation_weibull} for a range of values of $k$. The 10-year survival scenario is considered here. The number of observations is set to 5000. Left plot: A comparison of the kernel density estimates of the 10000 samples from the marginal posterior of $\gamma$ under the given model and the true marginal prior density of $\gamma$. The mixture with equal weight of $\text{Exponential}(1000)$ and $\text{Exponential}(1000)$ is used as the prior for $\gamma$. Right plot: A plot of the posterior median baseline hazard curve (black solid curve), the corresponding 95\% credible interval (light blue shaded area), the true hazard function defined by \eqref{eq:varying_degree_deviation_weibull} (blue dashed line) that the observations are simulated from and the estimated Weibull hazard function obtained from the posterior median of the shape and scale parameters (green dashed line). Here, the y-axis is plotted in log-scale. }
     \label{fig:walnuts_small_sample_size_varying_degree_non_weibull_10_year_OU_exponential_mixture}
\end{figure}

Next, Figure \ref{fig:walnuts_small_sample_size_varying_degree_non_weibull_10_year_OU_exponential_mixture} presents the posterior results corresponding to the varying degree of non-Weibull example using the mixture prior. Compared to Figure \ref{fig:small_sample_size_varying_degree_non_weibull_10_year_OU_prior_mean_0_01}, it is observed that the estimated posterior median hazard follows the true hazard curve slightly better for $k = 0.1$ similar to the scenario in Figure \ref{fig:small_sample_size_varying_degree_non_weibull_10_year_OU} from the main text, where the prior mean of the inverse gamma prior is 0.1. Thus, the chosen mixture prior seems to balance and retain parts of the advantages of a narrow prior for detection purposes and wide prior needed for the final model to actually capture the departure from the prior belief at the same time.

\subsection{Simulation setup with a piecewise constant hazard function as the prior belief} \label{app:piecewise_constant_sim}
An example of a setting which illustrates that using the incorrect functional form of the hazard function might lead to undesirable results is in connection with the monitoring procedure based on relative survival models studied in \cite{tran2026cusum}. For instance, it is seen that the observed false alarm probability over a given time period might significantly deviate from the desired nominal value if a model with a smooth baseline hazard is used when the true underlying baseline hazard is piecewise constant. Now, two additional simulation setups are performed to illustrate how the posterior $\gamma$ behaves in comparison to the prior when the prior belief is a piecewise constant function: one situation where the true hazard is indeed piecewise constant and one scenario where the true hazard is Weibull.

Assume that $\alpha_0^*(t) = {\sum_{l=1}^L \chi_l \mathbbm  1(t \in (t'_{l-1}, t'_l])}$ with $\chi$ and $l = 0, \dots, L$ having the same definitions as $k$ and $\Bar{\alpha}_k$ from \eqref{eq:piecewise_constant_log_haz_model}. Consequently, although the final log-hazard model $\alpha_0$ is itself piecewise constant, one explicitly assumes a prior assumption that the true underlying baseline hazard is also piecewise constant with a predefined number of jumps $L$ and knots $t_l'$ that might differ from the final model. Thus, this example is clearly different from the previous illustrations so far, where the assumed underlying baseline hazard form that one wants to examine against is a Weibull baseline.

Based on the above, two major scenarios are considered: First, the situation where the survival times originate from a piecewise constant baseline hazard will be explored. Thus, this corresponds to the case where the assumed functional form of the baseline hazard is correctly specified with respect to the true underlying hazard, subject to the follow-up interval of the model being partitioned finer than the true hazard. Next, the situation where the survival times are generated by a Weibull baseline is examined.

\subsubsection{True underlying baseline -- piecewise constant}
\begin{figure}[!tb]
     \centering
     \begin{subfigure}[b]{\panelwidth}
         \centering
         \includegraphics[width=\linewidth]{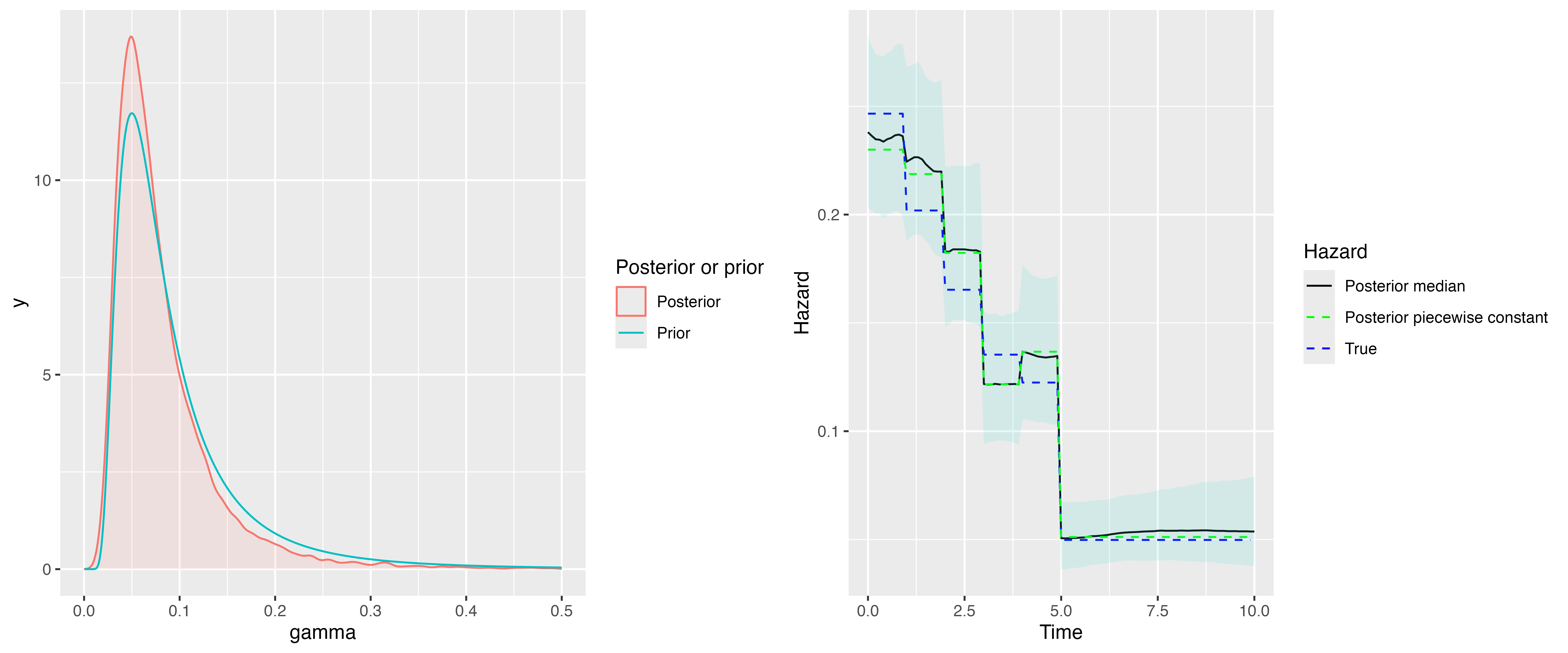}
         \caption{Correctly specified follow-up partition}
         \label{fig:small_sample_size_true_piecewise_constant_example_nr1_ou}
     \end{subfigure}
     \par\vspace{6pt}
     \begin{subfigure}[b]{\panelwidth}
         \centering
         \includegraphics[width=\linewidth]{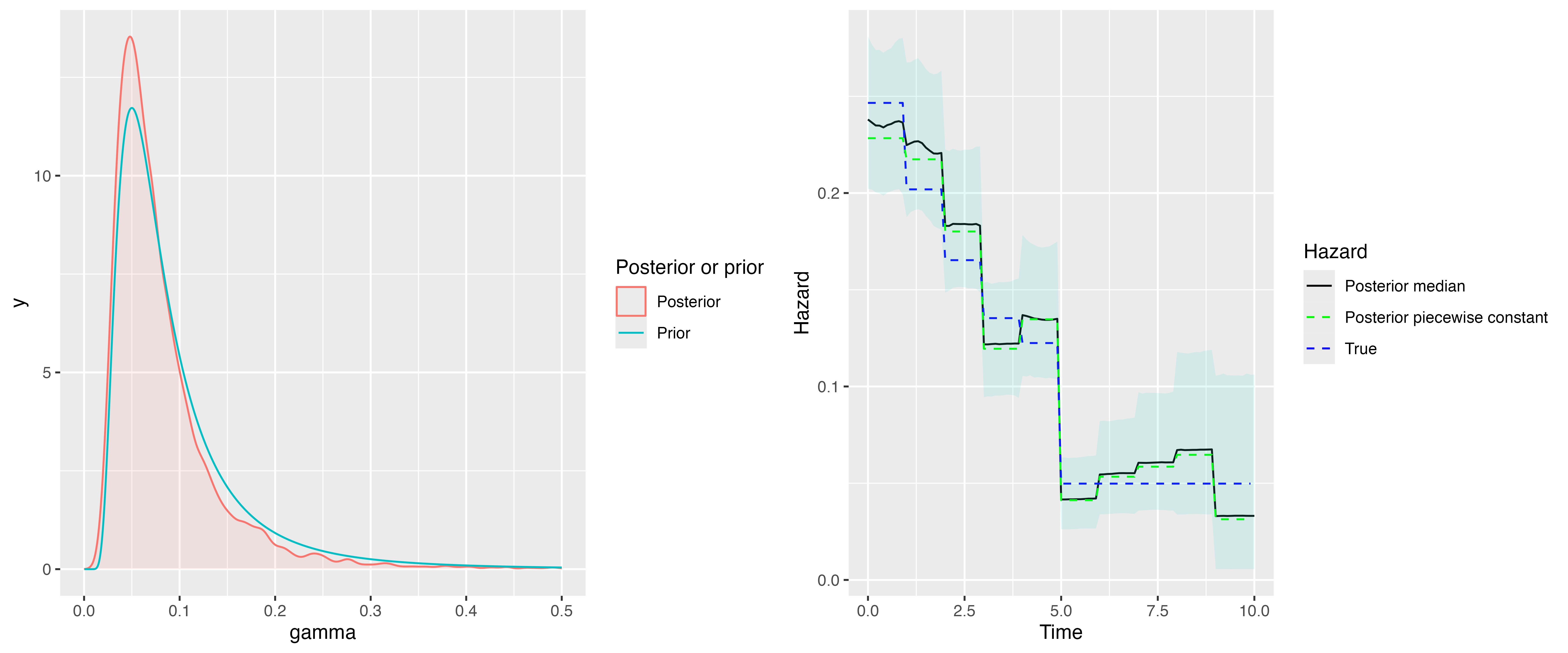}
         \caption{Correctly specified follow-up partition for the first five years}
         \label{fig:small_sample_size_true_piecewise_constant_example_nr2_ou}
     \end{subfigure}
     \caption{Results of the Ornstein-Uhlenbeck approach when the true underlying baseline hazard is piecewise constant. The 10-year survival scenario is considered here. The number of simulated observations is set to 5000. Left plot: A comparison of the kernel density estimates of the 10000 samples from the marginal posterior of $\gamma$ under the given model and the true marginal prior density of $\gamma$. The prior mean of $\gamma$ is 0.1 in this case. Right plot: A plot of the posterior median baseline hazard curve (black solid curve), the corresponding 95\% credible interval (light blue shaded area), the true piecewise constant hazard function (blue dashed line) that the observations are simulated from and the estimated piecewise constant hazard function obtained from the posterior median of $\chi_l$ (green dashed line). }
     \label{fig:small_sample_size_true_piecewise_constant_example_ou}
\end{figure}

\begin{figure}[!tb]
     \centering
     \begin{subfigure}[b]{\panelwidth}
         \centering
         \includegraphics[width=\textwidth]{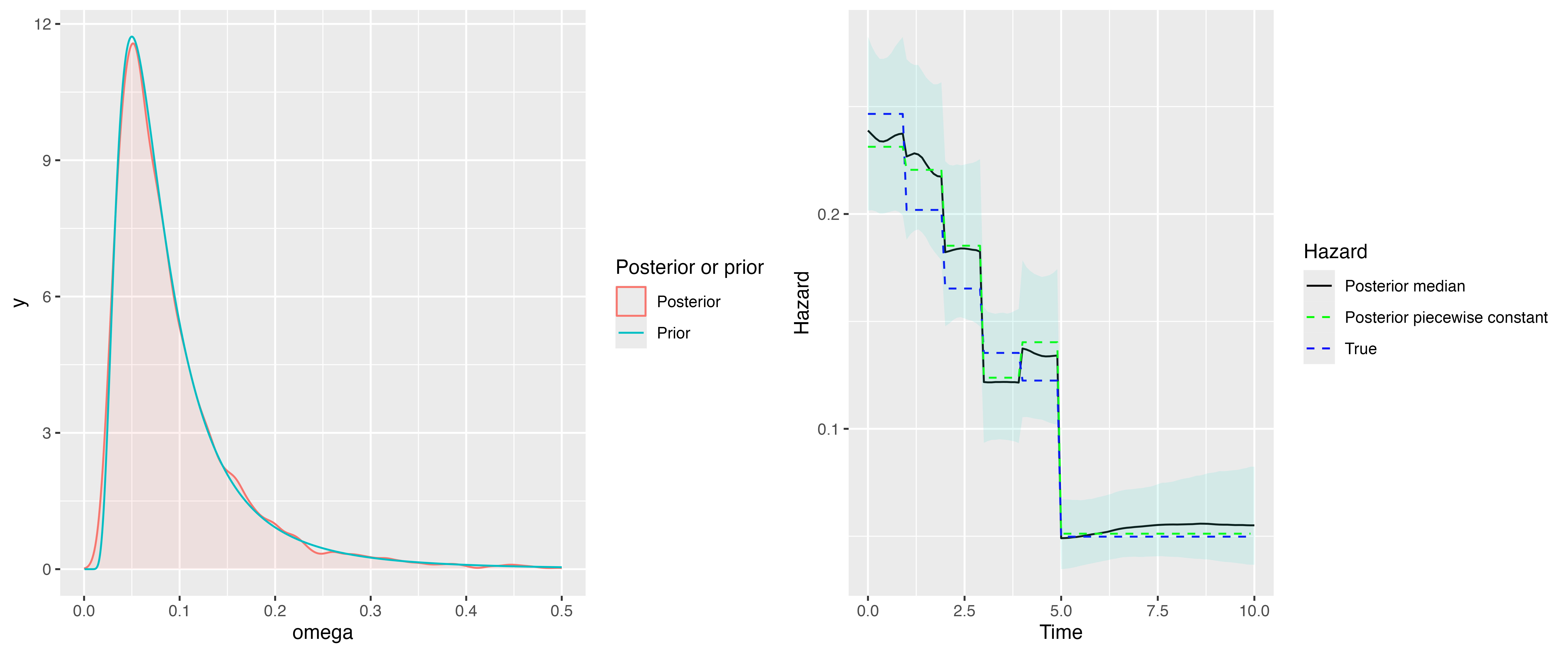}
         \caption{Correctly specified follow-up partition}
         \label{fig:small_sample_size_true_piecewise_constant_example_nr1_kinetic_langevin}
     \end{subfigure}
     \par\vspace{6pt}
     \begin{subfigure}[b]{\panelwidth}
         \centering
         \includegraphics[width=\textwidth]{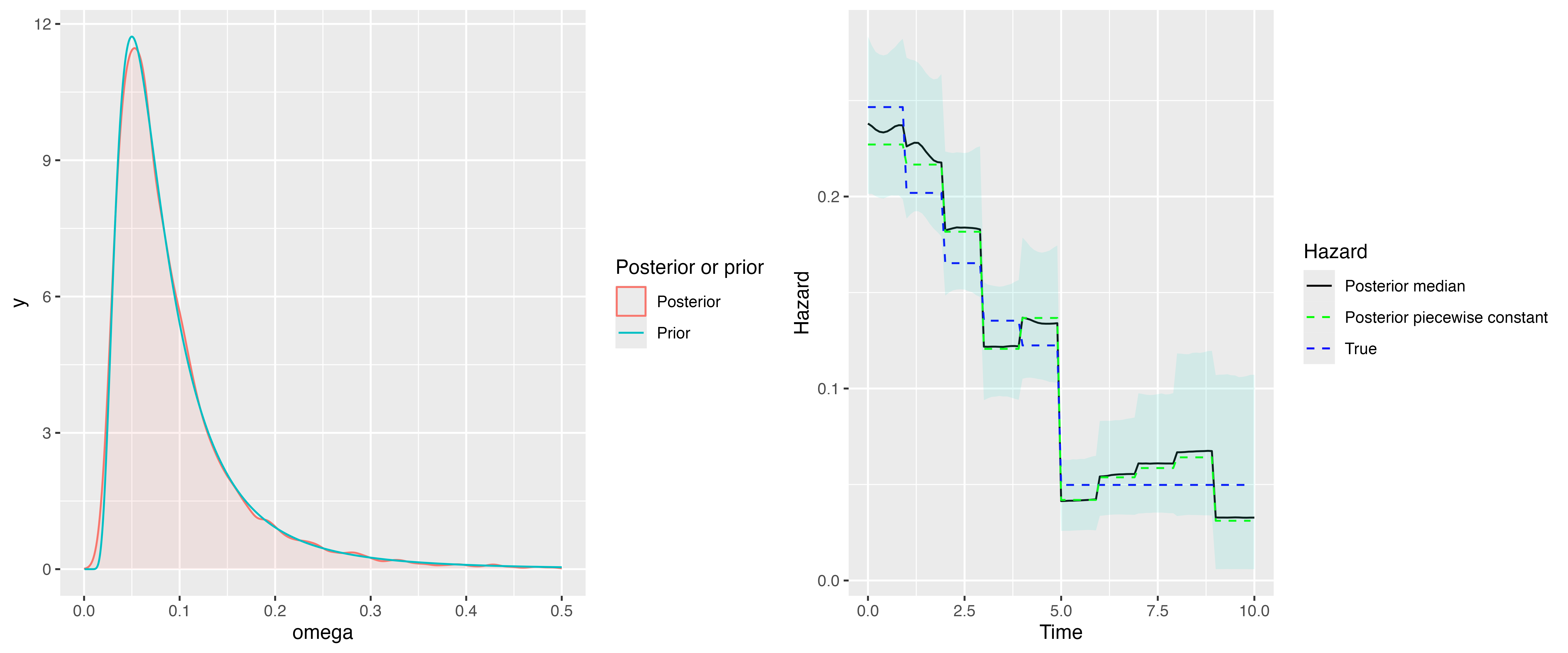}
         \caption{Correctly specified follow-up partition for the first five years}
         \label{fig:small_sample_size_true_piecewise_constant_example_nr2_kinetic_langevin}
     \end{subfigure}
     \caption{Results of the kinetic Langevin approach when the true underlying baseline hazard is piecewise constant. The 10-year survival scenario is considered here. The number of simulated observations is set to 5000. Left plot: A comparison of the kernel density estimates of the 10000 samples from the marginal posterior of $\gamma$ under the given model and the true marginal prior density of $\gamma$. The prior mean of $\gamma$ is 0.1 in this case. Right plot: A plot of the posterior median baseline hazard curve (black solid curve), the corresponding 95\% credible interval (light blue shaded area), the true hazard function that is the specified piecewise constant baseline hazard (blue dashed line) that the observations are simulated from and the estimated piecewise constant hazard function obtained from the posterior median of $\chi_l$ (green dashed line). }
     \label{fig:small_sample_size_true_piecewise_constant_example_kinetic_langevin}
\end{figure}

\begin{figure}[!tb]
     \centering
     \begin{subfigure}[b]{\panelwidth}
         \centering
         \includegraphics[width=\textwidth]{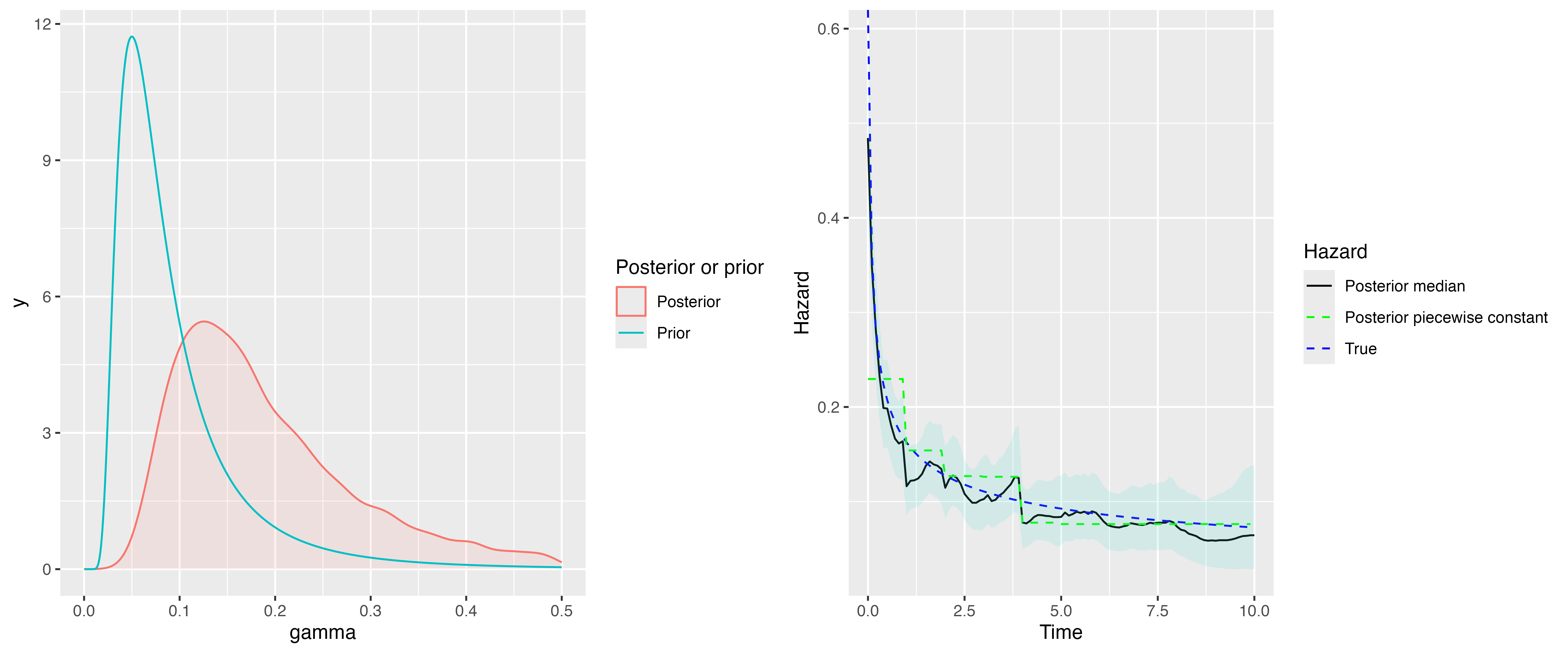}
         \caption{Yearly bands for the first five years, one single band for the last five years}
         \label{fig:small_sample_size_true_weibull_example_nr1_ou}
     \end{subfigure}
     \par\vspace{6pt}
     \begin{subfigure}[b]{\panelwidth}
         \centering
         \includegraphics[width=\textwidth]{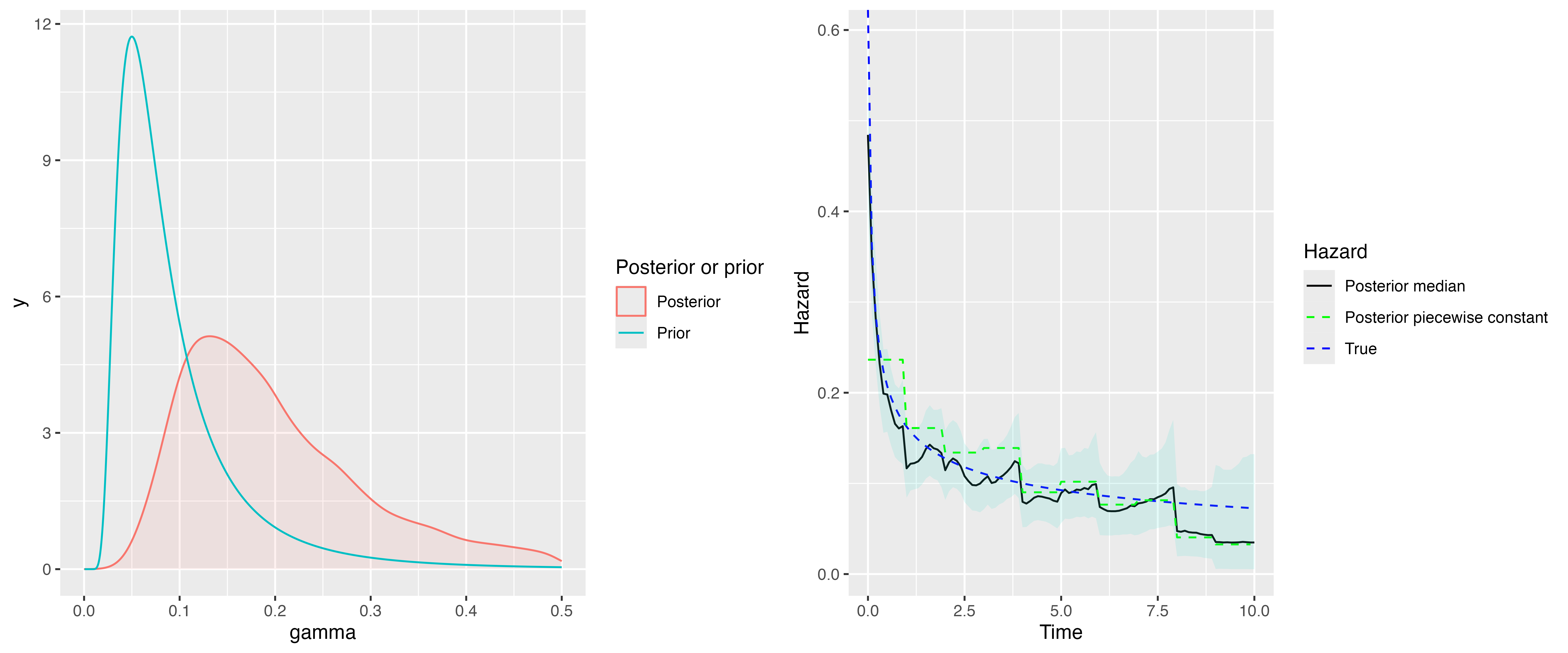}
         \caption{Yearly bands throughout the 10 years of follow-up}
         \label{fig:small_sample_size_true_weibull_example_nr2_ou}
     \end{subfigure}
     \caption{Results of the Ornstein-Uhlenbeck approach when the true underlying baseline hazard follows the Weibull baseline form. The 10-year survival scenario is considered here. The number of simulated observations is set to 5000. Left plot: A comparison of the kernel density estimates of the 10000 samples from the marginal posterior of $\gamma$ under the given model and the true marginal prior density of $\gamma$. The prior mean of $\gamma$ is 0.1 in this case. Right plot: A plot of the posterior median baseline hazard curve (black solid curve), the corresponding 95\% credible interval (light blue shaded area), the true Weibull baseline hazard function (blue dashed line) that the observations are simulated from and the estimated piecewise constant hazard function obtained from the posterior median of $\chi_l$ (green dashed line). }
     \label{fig:small_sample_size_true_weibull_example_ou}
\end{figure}

\begin{figure}[!tb]
     \centering
     \begin{subfigure}[b]{\panelwidth}
         \centering
         \includegraphics[width=\textwidth]{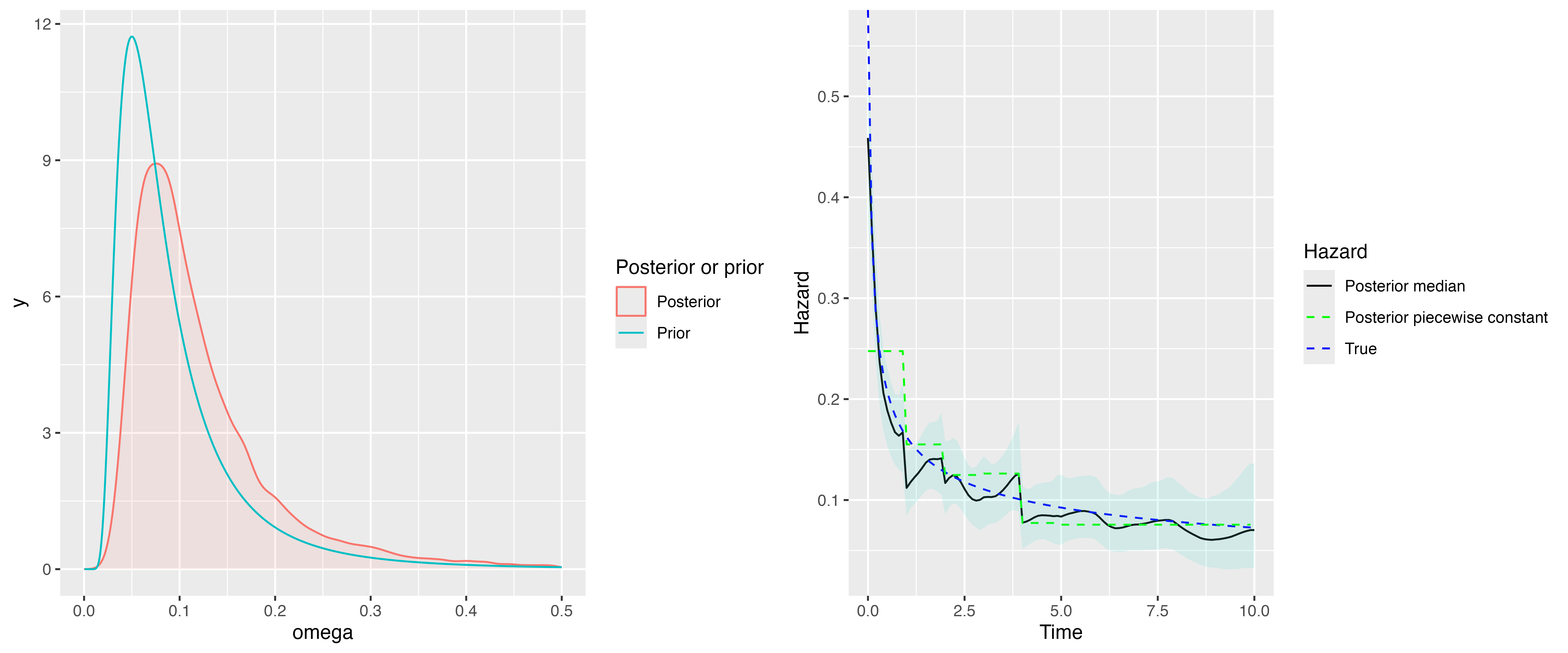}
         \caption{Yearly bands for the first five years, one single band for the last five years}
         \label{fig:small_sample_size_true_weibull_example_nr1_kinetic_langevin}
     \end{subfigure}
     \par\vspace{6pt}
     \begin{subfigure}[b]{\panelwidth}
         \centering
         \includegraphics[width=\textwidth]{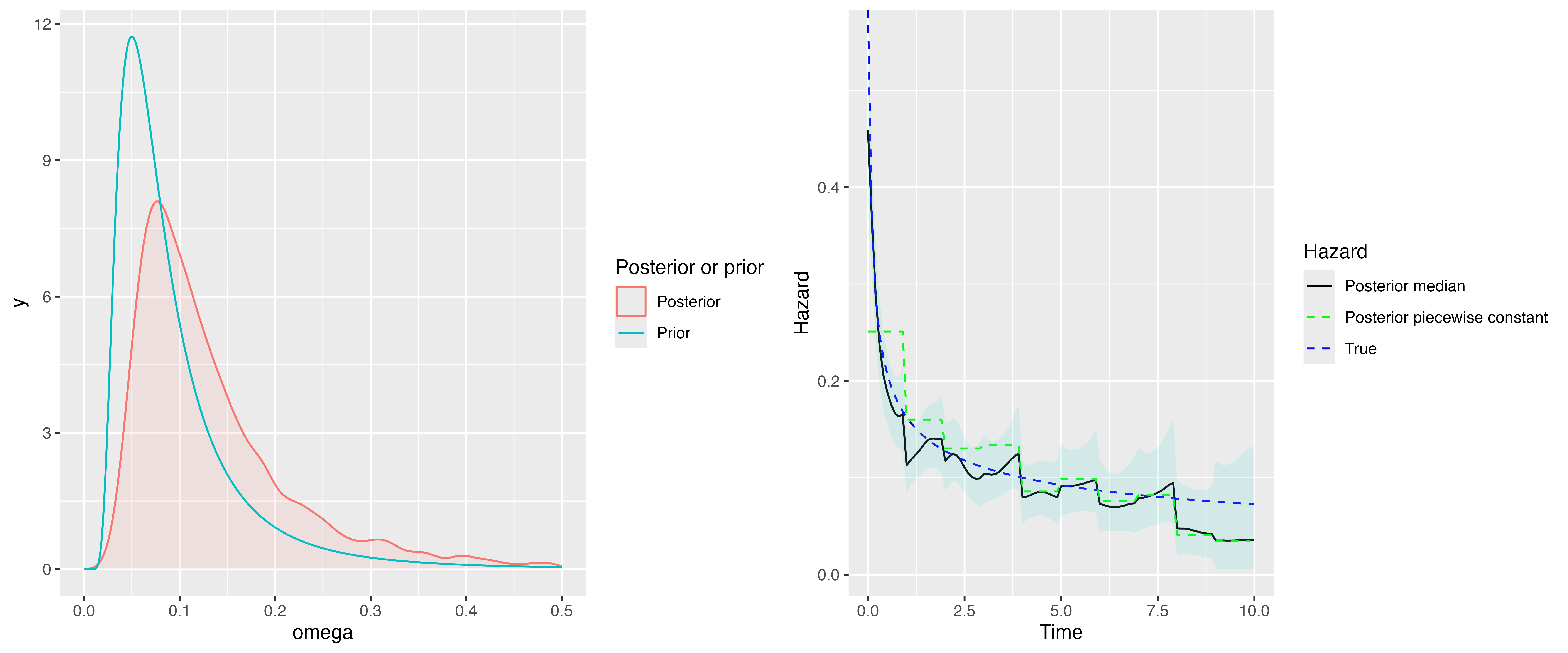}
         \caption{Yearly bands throughout the 10 years of follow-up}
         \label{fig:small_sample_size_true_weibull_example_nr2_kinetic_langevin}
     \end{subfigure}
     \caption{Results of the kinetic Langevin approach when the true underlying baseline hazard follows the Weibull baseline form. The 10-year survival scenario is considered here. The number of simulated observations is set to 5000. Left plot: A comparison of the kernel density estimates of the 10000 samples from the marginal posterior of $\omega$ under the given model and the true marginal prior density of $\omega$. The prior mean of $\omega$ is 0.1 in this case. Right plot: A plot of the posterior median baseline hazard curve (black solid curve), the corresponding 95\% credible interval (light blue shaded area), the true Weibull baseline hazard function (blue dashed line) that the observations are simulated from and the estimated piecewise constant hazard function obtained from the posterior median of $\chi_l$ (green dashed line). }
     \label{fig:small_sample_size_true_weibull_example_kinetic_langevin}
\end{figure}

In the preliminary example, the survival times are simulated from the following baseline hazard function: \begin{equation}
    \Tilde{h}_0(t) = {\sum_{a=1}^A \Tilde{\chi} \mathbbm  1(t \in (t''_{a-1}, t''_a])}
\end{equation}
Here, $\Tilde{\chi} = (-1.4, -1.6, -1.8, -2.0, -2.1, -3.0)$ (see, for instance, \citet{tran2026cusum} for the motivation behind this choice in a  relative survival setting for a particular cancer registry data set) with $t_0'' = 0$, $t_1''=1$, $t_2''=2$, $t_3''=3$, $t_4''=4$, $t_5''=5$ and $t_6''=10$. In other words, $A = 6$ and the baseline hazard changes yearly for the first five years before being constant for the remaining last five years.

Based on the above, two settings of the survival model are considered. First, the knots of the assumed baseline hazard $h_0^*$ are identical to the above, i.e. the partition of the 10-year follow-up interval of $h_0^*$ is identical to the true partition. Using the O-U model, the only additional prior information that needs to be specified is related to $\chi_l$. To simplify the setting for illustration purposes, a normal prior with mean -3 and standard deviation 3 is chosen for $\chi_l$. For the second specification, instead of having a single band between 5 and 10 years of follow-up, the given time period is now also partitioned into yearly bands such that $A = 10$ and $t''_a - t''_{a-1} = 1$ for $a = 1, \dots, A$. Thus, the first five years will be correctly specified while the assumed piecewise constant hazard has now a finer splitting compared to the true baseline hazard.

According to the left plots of Figure \ref{fig:small_sample_size_true_piecewise_constant_example_nr1_ou}, the kernel density estimate of the posterior samples of $\gamma$ is comparable to the specified prior density, with the posterior having a slightly lighter tail and smaller mean. This indicates that there is no evidence that the global form of the true underlying baseline hazard is different from the specified a priori functional form $h_0^*(t)$. The right plot of the same figure shows how the final hazard function obtained by the posterior median of $\Bar{\alpha}_k$ and the posterior piecewise constant baseline hazard using the median of $\chi_l$ compare to the true hazard. Except for the first two years, the global shape of the true hazard is captured adequately well.

Inspecting the case where the partition of the last five years of the follow-up period is misspecified, the plots of Figure \ref{fig:small_sample_size_true_piecewise_constant_example_nr2_ou} show a similar result as before. Thus, it seems to be that even with the misspecification of the last five years of the follow-up partition, the results still indicate that the true underlying hazard does not significantly deviate from the assumed $h_0^*$. Therefore, as long as the actual functional form between $h_0^*$ and $\Tilde{h}_0$ matches, the method does not inform about the knot locations being misspecified.

Finally, a duplicate of the two scenarios from the above is also performed using the kinetic Langevin approach instead. Based on Figure \ref{fig:small_sample_size_true_piecewise_constant_example_kinetic_langevin}, one arrives at similar conclusions, with the final posterior median hazard being comparable to the results from the O-U approach. Therefore, it seems like the kinetic Langevin approach does not change anything dramatically here in contrast to the example presented in Section \ref{sec:flexible_hazard_kinetic_langevin}.

\subsubsection{True underlying baseline -- Weibull}

In the preceding section, a piecewise constant functional form is used for $h_0^*$ when the true underlying baseline hazard inherits the same traits. Now, let \eqref{eq:weibull_individual_haz_eq} be the true underlying hazard for a given individual $i$ instead such that $\Tilde{h}_0(t) = \Tilde{a} \Tilde{b} t^{\Tilde{a}-1}$ with the same specifications of the baseline parameters and regression coefficients as in Section \ref{sec:simple_illustrations}. Thus, the assumed baseline hazard $h_0^*$ is now misspecified with respect to the true underlying hazard as the latter is now continuous.
Figure \ref{fig:small_sample_size_true_weibull_example_ou} shows that the kernel density estimates based on the posterior samples of $\gamma$ are clearly shifted towards larger values compared to the defined prior. Even with the rather volatile final posterior median hazard induced by the assumed $h_0^*$ when the true hazard is smooth, the global form of the Weibull baseline is adequately captured, especially when the finer splitting of the last five years of the follow-up is omitted. Hence, the results of the model clearly indicate that the true underlying hazard has a different form than the assumed $h_0^*$.

Finally, the kinetic Langevin approach is applied to the same setup. Not surprisingly, the overall picture is still the same as with the O-U approach based on Figure \ref{fig:small_sample_size_true_weibull_example_kinetic_langevin}. The only subtle difference is that the final posterior median hazard curves obtained from the kinetic Langevin model are slightly smoother compared to the O-U approach, which is the main motivation behind using the kinetic Langevin approach in the first place. Nevertheless, the effect of smoothing is not as strong compared to the illustration presented in Section \ref{sec:flexible_hazard_kinetic_langevin}. This could indicate that the smoothing effect of the kinetic Langevin approach is stronger whenever the assumed baseline hazard form is continuous.

\section{Additional table} \label{app:table}
\begin{table}[!htb]
		\begin{centering}
			\caption{Overview of the covariates used in the simulations, with the corresponding parameter value used and proportion of observations simulated to be in each category for the categorical covariates. Age is simulated from a normal distribution with mean 75 and standard deviation 10, truncated at 50 and 105. See \citet{Tran2022} for details about the medical interpretations of the covariates. Reproduced from \citet[Table~A.1]{tran2026cusum} (\url{https://doi.org/10.1177/09622802251411540}), published under a CC BY 4.0 licence (\url{https://creativecommons.org/licenses/by/4.0/}).}
               \label{table:covariates_sim}
			\par\end{centering}

		\centering{}%
		\begin{adjustbox}{width=0.75\textwidth}
		\begin{tabular}{ccc}
			\hline
			Variable & $\beta$ & Proportion \tabularnewline
			\hline
			Gender = Male & $\cdot$ &  50.00\% \tabularnewline
			Gender = Female & $0.005$ & 50.00\% \tabularnewline
			\hline
			ICD indicator = 0 (Rectum) & $\cdot$ &  27.00\% \tabularnewline
			ICD indicator = 1 (Right colon or appendix) & $0.500$ &  44.00\% \tabularnewline
			ICD indicator = 2 (Left colon) & $0.200$ &  28.00\% \tabularnewline
			ICD indicator = 3 (Unspecified location or colon polyps) & $0.300$ &  1.00\% \tabularnewline
            \hline
           	Morphology type = Adenocarcinoma & $\cdot$ &  90.00\% \tabularnewline
        	Morphology type = Mucinous carcinoma &  $-0.050$ &  10.00\% \tabularnewline
			\hline
           	SEER  stage = Distant & $\cdot$ &  20.00\% \tabularnewline
           	SEER  stage = Localised & $-3.000$ &  20.00\%\tabularnewline
        	SEER  stage = Regional & $-1.750$ &  55.00\% \tabularnewline
        	SEER  stage = Unknown & $-1.000$ &  5.00\% \tabularnewline
        	\hline
			Surgery group = 0 (Major surgery) & $\cdot$ &  82.75\% \tabularnewline
			Surgery group = 1 (Minor surgery) & $1.500$ &  17.15\% \tabularnewline
			Surgery group = 2 (No surgery) & $2.500$ &  0.10\% \tabularnewline
			\hline
		\end{tabular}
		\end{adjustbox}
\end{table}

\end{document}